\pdfoutput=1
\documentclass{article}
\usepackage[margin=2cm]{geometry}
\usepackage{graphicx}
\usepackage[utf8]{inputenc}
\usepackage[T1]{fontenc}
\usepackage{lmodern}
\usepackage{microtype}
\usepackage{amsfonts}
\usepackage{amssymb, amsmath, amsthm}
\usepackage{booktabs}
\usepackage{array}
\usepackage{adjustbox}
\usepackage{xspace}
\usepackage{xcolor}
\usepackage{siunitx}
\usepackage{subcaption}
\usepackage{float}
\usepackage[section]{placeins}
\usepackage{fullpage}
\usepackage{authblk}
\usepackage[numbers,sort&compress]{natbib}
\usepackage[colorlinks=true,allcolors=blue!55!black]{hyperref}

\newcommand{\articledoi}{https://doi.org/10.1016/j.chaos.2026.119729}
\newcommand{\articleref}{\textit{Chaos, Solitons \& Fractals} \textbf{218}, 119729 (2027)}

\hypersetup{pdftitle={Cue-dependent dispersal turns ecological sinks into traps or into barriers to spatial rescue},
  pdfauthor={Seba Contreras, Pablo Moisset de Espan\'es, Rodrigo Ramos-Jiliberto},
  pdfsubject={Accepted manuscript. Version of record: Chaos, Solitons \& Fractals 218, 119729 (2027), https://doi.org/10.1016/j.chaos.2026.119729},
  pdfkeywords={metacommunity, informed dispersal, ecological trap, habitat selection, rescue effect, piecewise-smooth systems, foodweb}}
\graphicspath{{figures/}}
\newcolumntype{L}[1]{>{\raggedright\arraybackslash}p{#1}}
\newcommand{\Tmid}{\ensuremath{T_{\rm mid}}\xspace}
\newcommand{\SuppInf}{Supplementary Information\xspace}
\makeatletter 
\renewcommand*\l@subsection{\@dottedtocline{2}{1.5em}{3em}}
\makeatother

\title{Cue-dependent dispersal turns ecological sinks\\ into traps or into barriers to spatial rescue}

\author[1]{Seba Contreras\thanks{Corresponding author: contreras@buaa.edu.cn}}
\author[2]{Pablo Moisset de Espan\'es}
\author[2]{Rodrigo Ramos-Jiliberto\thanks{Corresponding author: rodrigo.ramos@umayor.cl}}
\affil[1]{Hangzhou International Innovation Institute, Beihang University, Hangzhou, China}
\affil[2]{GEMA Center for Genomics, Ecology and Environment, Universidad Mayor, Camino La Pir\'amide 5750, Huechuraba, Santiago, Chile}
\date{}

\begin{document}
\addtocontents{toc}{\protect\setcounter{tocdepth}{-1}} 

\maketitle
\vspace{-2.5em}
\begin{center}
\fbox{\begin{minipage}{0.94\textwidth}
\small\linespread{1.05}\selectfont
\textbf{Accepted manuscript} of an article published in \textit{Chaos, Solitons \& Fractals} (accepted 21 December 2026).
Please cite the published version:
S.~Contreras, P.~Moisset de Espan\'es, R.~Ramos-Jiliberto. Cue-dependent dispersal turns ecological sinks into traps or into barriers to spatial rescue. \articleref. \url{\articledoi}\\[0.3em]
\copyright{} 2026. This manuscript version is made available under the CC BY-NC-ND 4.0 license:\\
\url{https://creativecommons.org/licenses/by-nc-nd/4.0/}
\end{minipage}}
\end{center}

\begin{abstract}
Dispersal routes in heterogeneous landscapes often cross sites where species cannot persist. We study how informed, cue-dependent dispersal determines whether such a harsh site, lying between a community and a better site, permits or blocks colonization of the better site. We model a three-site, 70-species trophic metacommunity with thermal adaptation and consumer dispersal that combines an informed term, in which consumers compare adjacent sites through hunger, perceived predation risk (fear), or both, with random, cue-independent dispersal. A foodweb assembled at an origin site can reach a colder, more favorable destination only through a warm bridge that is a sink for a fraction of consumers. Sink severity increases with temperature, but a lure can bias how consumers perceive it. Under fear-driven dispersal, the predator-free bridge becomes a trap that attracts consumers. Under hunger-driven dispersal, consumers correctly avoid entering the warm bridge, which becomes a barrier that can be overcome by a lure. Weak random dispersal also overcomes the barrier, restoring most of the colonization of the destination (spatial rescue) with negligible biomass loss. A lure and random dispersal act as substitutes, but at matched rescue levels and without thermal adaptation, the lure costs about seventy times more consumer biomass per rescued consumer. Fast thermal adaptation turns the bridge into a stepping stone for the consumers that enter it. Our study shows that the consequences of spatial heterogeneity for metacommunity dynamics are shaped by the cues species use to guide their dispersal.

\end{abstract}

\clearpage
\section{Introduction}
Ecosystems consist of multitrophic species networks distributed across patchy landscapes \cite{pillai2010patch,pillai2011metacommunity} that vary environmentally \cite{gronroos2013metacommunity}. Metacommunity theory investigates how spatial dynamics and local interactions jointly sustain biodiversity \cite{leibold2004metacommunity,chase2020biodiversity}. Under environmental change, species persist mainly through two mechanisms. First, they track suitable conditions through dispersal, which provides spatial insurance \cite{loreau2003biodiversity} whose strength varies among trophic groups \cite{Limberger2019}. Second, they adapt locally, which can restore positive growth in declining populations, i.e., evolutionary rescue \cite{gomulkiewicz1995demographic,klausmeier2020ecological,van2023high}. Classical models treat these mechanisms as independent and dispersal as a fixed, unconditional rate. However, dispersal is often costly \cite{bonte2012costs} and condition-dependent \cite{bowler2005causes,clobert2009informed,thierry2024interplay}. Although each is generally beneficial, dispersal and adaptation can be detrimental in combination \cite{thompson2019conflict}, particularly under rapid environmental change \cite{fielding2020eco}. Rapidly adapting species can monopolize local habitats through priority effects, preventing slower adapters from shifting their geographic ranges \cite{Urban2009Community,de2016evolving,thompson2019conflict}. Monopolization is strongest in species-poor metacommunities \cite{fajgenblat2024dispersal}, and rapid evolution can also buffer regional coexistence \cite{wittmann2018eco}.

Regional biodiversity is most threatened when dispersal routes cross sinks, i.e., sites where a species cannot persist without immigration \cite{pulliam1988sources}. A sink is an ecological trap when organisms prefer it to the site they come from \cite{schlaepfer2002ecological,robertson2006framework,hale2015evaluating}, and a behavioral barrier when they avoid it and are confined behind it. Alternatively, species can use a sink as a stepping stone to reach favorable sites beyond it, provided that they enter the sink, come to persist there, for instance by adapting to it, and move on \cite{saura2014stepping}. However, organisms have a limited perceptual range \cite{lima1996towards}. Most rely on local cues \cite{lin2013difference} and can misjudge habitat quality \cite{sih2013understanding}. Whether the cue--habitat quality mismatches that underlie ecological traps \cite{mortier2020trapped,robertson2016evolutionary} can also overcome otherwise impassable barriers remains unresolved.

Conversely, accurate information can itself confine organisms, which then settle where their fitness is highest, as in the ideal free distribution \cite{fretwell1969territorial}. Where sites differ in quality but do not change over time, selection disfavors dispersal that ignores local conditions \cite{hastings1983can,mcpeek1992evolution}, and moving into a sink lowers fitness \cite{holt1985population}. These results concern a single population and leave open what correct avoidance of a sink costs a species embedded in a foodweb when better sites lie beyond the sink.

In foodwebs, consumers moving between sites balance resource limitation (hunger) against perceived predation risk (fear) \cite{lima1990behavioral}, a trade-off that has no single, simple currency \cite{houston2014foraging}. Hunger and fear can rank the same site in opposite ways. A site that is too warm but empty of predators is safe for prey but metabolically costly to them. The cue a species follows may thus determine whether an unfavorable site attracts it, repels it, or lets it through.

Here, building on \cite{moisset2026dispersal}, we construct a multitrophic, three-site metacommunity model of piecewise-smooth coupled ordinary differential equations with informed dispersal, random dispersal, and thermal adaptation of species. Through informed dispersal, which is cue-dependent, consumers move only toward a neighboring site that they perceive as better. Through random dispersal, they leave their site at a constant rate that does not depend on environmental cues. The three sites are in series: an origin, a warm bridge, and a colder, more favorable destination. Consumers are initially present only at the origin. We use our model to determine the conditions under which they can cross the harsh, warm bridge and colonize the destination. Two bridge properties are relevant: its temperature (higher than favorable) and its lure, i.e., an offset to its quality as perceived by dispersers. Without random dispersal, consumers enter the bridge only when the lure exceeds a threshold set by the pre-dispersal state of the metacommunity. When the lure exceeds this threshold, the bridge is an ecological trap for the consumers that cannot persist on it. When the lure is below this threshold, the bridge is a behavioral barrier. Under fear-driven dispersal, the threshold is negative for most consumers, which therefore enter the bridge without a lure. In a deterministic model, any positive flux, however small, seeds exponential growth wherever a consumer can grow, so the effect of vanishing random dispersal may depend on the duration of the dispersal process. We address three questions. First, how does a metacommunity respond to a sink and its lure under fully informed dispersal driven by hunger, fear, or both? Second, how do random dispersal and thermal adaptation on the bridge modify these responses? Third, do the lure and random dispersal act additively or as substitutes, and what does each cost the origin in terms of biomass to achieve a given fraction of rescued consumer species?
\section{Methods}

\subsection{The model: local dynamics and thermal adaptation}

\begin{figure}[!htbp]
    \centering
    \includegraphics[width=0.92\textwidth]{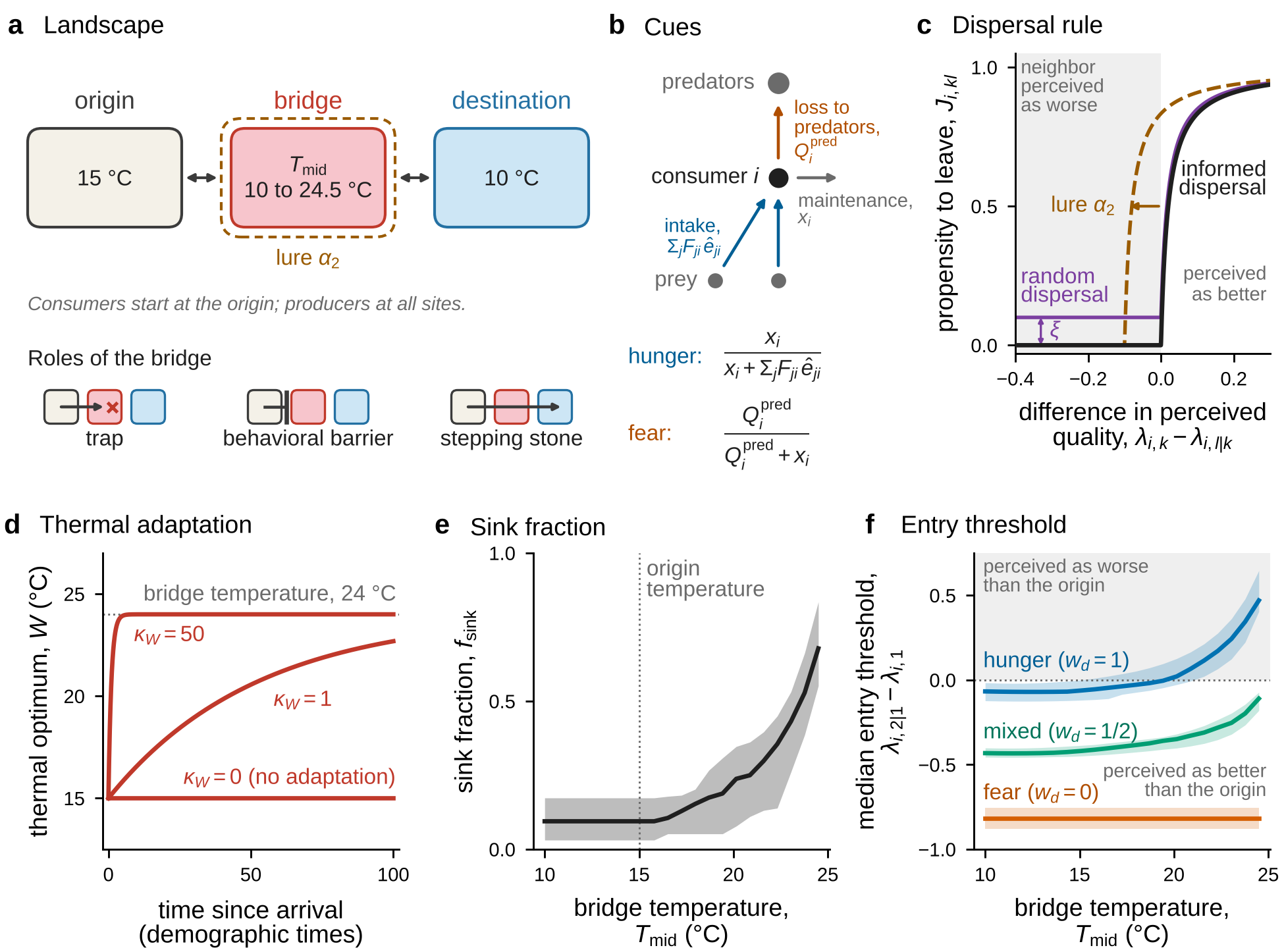}
\caption{\textbf{Configuration of the experiments on cue-dependent dispersal in a three-site metacommunity.} \textbf{a.} Landscape, with the site temperatures. Until we connect the sites, at $t_c$, consumers are present only at the origin. Arrows: dispersal between adjacent sites. Dashed outline: the lure $\alpha_2$, which makes consumers perceive the bridge as better than it is. Pictograms: roles of the bridge for a consumer (Section~\ref{sec:design}). A sink is a site where the consumer cannot persist without immigration. The bridge is a trap if it is a sink that the consumer perceives as better than the origin and enters, a behavioral barrier if the consumer does not perceive it as better and stays at the origin, and a stepping stone if the consumer crosses it and it is not, or is no longer, a sink. \textbf{b.} Cues: hunger compares the maintenance of consumer $i$ with its intake from prey, and fear compares its loss to predators with its maintenance (Eq.~\eqref{eq:ell}). \textbf{c.} Dispersal rule: propensity to leave a site against the difference in perceived quality between this site and the neighboring site (Eq.~\eqref{eq:J_disp}), for informed dispersal alone (black), with a lure (dashed) and with random dispersal (purple), both drawn at 0.1 for visibility. \textbf{d.} Thermal adaptation (schematic): thermal optimum of a population that arrives on the bridge (\SI{24}{\celsius}) with the optimum of the origin, without adaptation ($\kappa_W = 0$), with slow adaptation ($\kappa_W = 1$) and with fast adaptation ($\kappa_W = 50$). The curves follow a reduced form of \SuppInf, Eq.~\eqref{eqn:W_adaptation}, with constant intake. At arrival, thermal performance (\SuppInf, Eq.~\eqref{eq:rho_si}) is 0.22 on the bridge, and it is 1 at the optimum. Demographic time: Section~\ref{sec:protocol}. \textbf{e.} Sink fraction $f_{\rm sink}$, i.e., the fraction of the consumers alive at the origin at $t_c$ for which the bridge is a sink (\SuppInf, Eq.~\eqref{eq:fsink}). \textbf{f.} Entry threshold (Eq.~\eqref{eq:dlam}), median over the consumers of a seed, per scenario. In e and f, lines and bands are medians and interquartile ranges over 20 seeds (replicate foodwebs).} \label{fig:Figure_1}\label{fig:schematic}
\end{figure}

We simulate three sites in series: the origin ($k = 1$), the bridge ($k = 2$) and the destination ($k = 3$), with a pool of $n_S = 70$ species (Fig.~\ref{fig:schematic}a). The local foodweb dynamics follow the allometric trophic network model \cite{brose2006allometric,gauzens2023atnr}, and thermal performance, thermal adaptation and the allometric scaling of dispersal follow \cite{moisset2026dispersal}. Trophic levels are prey-averaged and counted from the producers, which are at level 0, so that herbivores are at level 1. Four elements are new (\SuppInf, Table~\ref{tab:compare}). First, the dispersal rules, i.e., the mechanisms by which consumers decide to move: a consumer compares its site with the neighboring site through two cues, hunger and fear, instead of responding only to its fitness at the site of departure. Second, a lure can bias how consumers perceive one site, so that we can compare biased information with random dispersal. Third, the foodweb assembles at the origin of a designed chain of sites, so that consumers must colonize the other sites. Fourth, we ask whether consumers cross a sink and at what biomass cost, instead of how many species coexist, and we predict from the state before dispersal which consumers enter the bridge.

The biomass $B_{i,k}$ of species $i$ at site $k$ follows
\begin{align}
\dot{B}_{i,k} &= \hat{r}_{i,k} G_{i,k} B_{i,k} - x_{i,k} B_{i,k} + B_{i,k} \sum_j F_{ji,k} \hat{e}_{ji,k} - \sum_j B_{j,k} F_{ij,k} - \sigma_i{B}_{i,k}\sum_l D_{i,kl}  + \sum_l D_{i,lk} {B}_{i,l}, \label{eq:biomass}\\
G_{i,k} &= 1-\frac{\sum_j \alpha_{ij}B_{j,k}}{K_{i,k}},\label{eq:G}\\
F_{ij,k} &= \frac{a_{ij,k} B_{i,k}^{q_h}}{1+c_{j,k} B_{j,k} + \sum_m h_{mj,k} a_{mj,k} B_{m,k}^{q_h}}, \label{eq:F}
\end{align}
where $\hat{r}_{i,k}$ is the growth rate of producers, $x_{i,k}$ the metabolic rate of consumers (maintenance), and $\hat{e}_{ji,k}$ the efficiency with which consumer $i$ converts prey $j$ into biomass. $G_{i,k}$ limits producer growth by competition among producers, with competition coefficients $\alpha_{ij}$ ($\alpha_{ii} = 1$, $\alpha_{ij} = 0.2$) and carrying capacity $K_{i,k}$. $F_{ij,k}$ is the consumption of species $i$ per unit biomass of consumer $j$, with attack rate $a_{ij,k}$, handling time $h_{ij,k}$, intraspecific interference $c_{j,k}$ and Hill exponent $q_h$. With $q_h = 1.2$, the per capita loss of a prey to its predators decreases to zero as the prey becomes rare. Rare prey therefore have a refuge from predation, e.g., a population that has just arrived at a site. $D_{i,kl}$ is the dispersal rate from site $k$ to site $l$. Consumers have $\sigma_i = 1$ and producers $\sigma_i = 0$, i.e., the dispersal of producers does not reduce their local biomass (\SuppInf, Section~\ref{si:pars}; parameter values: Table~\ref{tab:pars}).

The parameters $r, x, a, h, c, K$ of Eqs.~\eqref{eq:biomass}--\eqref{eq:F} follow the Arrhenius form of \cite{gauzens2023atnr} at the site temperature $T_k$. The thermal performance $\rho(W_{i,k}, T_k) \in [0, 1]$ scales the growth rate of producers, $\hat{r}_{i,k} = r_{i,k}\,\rho(W_{i,k}, T_k)$, and the conversion efficiency of consumers, $\hat{e}_{ij,k} = e_{ij}\, \rho(W_{j,k},T_k)$, where $W_{i,k}$ is the thermal optimum (\SuppInf, Section~\ref{si:rho}).

Thermal adaptation moves the thermal optimum of a local population, at which its thermal performance is maximal, toward the temperature of its site, at a rate set by $\kappa_W$. Consider the invertebrates of three ponds in a row, the middle one warmed by a city~\cite{brans2017heat}: a consumer with the thermal optimum of the origin has a low thermal performance in the warm pond. If its population persists there, e.g., through immigration, its thermal optimum moves toward the local temperature (Fig.~\ref{fig:schematic}d) and its thermal performance recovers. With $\kappa_W = 0$, consumers keep the thermal optimum of the origin at every site, and with $\kappa_W = 50$ (fast adaptation), the characteristic adaptation time on the bridge is about one demographic time (Section~\ref{sec:protocol}).

\subsection{Environmental cues and the dispersal rule}\label{sec:structure}

Consumers may respond to two cues, hunger and fear, computed from the per capita growth rate without dispersal,
\begin{align}
    Q_{i,k} & = Q_{i,k}^{\rm res} - Q_{i,k}^{\rm pred},\qquad
    Q_{i,k}^{\rm res}  = \sum_j F_{ji,k} \hat{e}_{ji,k} - x_{i,k}, \qquad
    Q_{i,k}^{\rm pred} = \frac{1}{B_{i,k}}\sum_j B_{j,k} F_{ij,k},\label{eq:Q}
\end{align}
where $Q_{i,k}^{\rm res}$ is the balance between intake and maintenance and $Q_{i,k}^{\rm pred}$ the per capita loss to predators. We normalize both with the metabolic rate $x_{i,k}$,
\begin{align}
    \ell^{\rm hunger}_{i,k} = \frac{x_{i,k}}{x_{i,k} + \sum_j F_{ji,k} \hat{e}_{ji,k}}, \qquad
    \ell^{\rm fear}_{i,k} = \frac{Q_{i,k}^{\rm pred}}{Q_{i,k}^{\rm pred} + x_{i,k}}.\label{eq:ell}
\end{align}
The hunger cue $\ell^{\rm hunger}_{i,k}$ is the share of maintenance in maintenance plus intake ($1/2$ when both balance), and the fear cue $\ell^{\rm fear}_{i,k}$ the share of predation in predation plus maintenance (0 without predators; Fig.~\ref{fig:schematic}b). Since maintenance rises with temperature, whereas $\rho$ scales only the intake, the hunger cue also depends on temperature. The perceived unsuitability of site $k$ to species $i$ is
\begin{equation}
    \lambda_{i,k} = w_d\left(\ell^{\rm hunger}_{i,k} - \frac{1}{2}\right) + \left(1 - w_d\right)\ell^{\rm fear}_{i,k},\label{eq:lambda}
\end{equation}
where $w_d$ weights hunger relative to fear: $w_d = 1$, 0 and $1/2$ in the hunger, fear and mixed scenarios.

The dispersal rate is $D_{i,kl} = J_{i,kl}\, D^\star_{i}/d_{kl}$, with $d_{kl}$ the distance between adjacent sites and $D^\star_i/d_{kl}$ the maximal dispersal rate. Here $D^\star_i = D_0 M_i^{1/4}$, where $D_0$ is the dispersal ability and $M_i$ the body mass \cite{ortiz2023scaling,straus2023macroecological}. The propensity to leave, $J_{i,kl} \in [0, 1]$, is fixed at $J_{i,kl} = 1$ for producers. For consumers,
\begin{equation}
    J_{i,kl} = \left(1 - \xi\right)\, g\!\left(\lambda_{i,k} - \lambda_{i,l|k} + \alpha_l\right) + \xi, \qquad g(u) = \mathcal{H}(u)\,\frac{u}{u_0 + u},\label{eq:J_disp}
\end{equation}
with $\mathcal{H}$ the Heaviside function and $\lambda_{i,l|k}$ the perceived unsuitability of the adjacent site $l$ as assessed from site $k$ (\SuppInf, Section~\ref{si:landscape}). Through the informed term, $(1 - \xi)\,g$, a consumer moves only to a site that it perceives as better (lower $\lambda$, lure included), with $g = 1/2$ when the difference in perceived quality equals the half-saturation $u_0 = 0.02$ (Fig.~\ref{fig:schematic}c). We introduce two departures from perfectly informed dispersal: an information bias, whereby consumers misperceive the quality of a site, and random dispersal, whereby consumers leave their site regardless of the information they perceive. The information bias is the lure $\alpha_l$, an additive offset to the perceived quality of site $l$ as assessed from a neighboring site. An example is artificial light at night, which attracts insects into unsuitable habitat \cite{schlaepfer2002ecological,robertson2006framework}. Only the bridge has a lure, $\alpha = (0, \alpha_2, 0)$. The share of random dispersal, $\xi$, is the fraction of the maximal dispersal rate at which a consumer leaves regardless of the cues.

The informed term is continuous but piecewise smooth: its slope jumps where the argument of $g$ in Eq.~\eqref{eq:J_disp} is zero, i.e., across the switching surface $\lambda_{i,k} - \lambda_{i,l|k} + \alpha_l = 0$, on which the species perceives both sites, lure included, as equally good. With the removal of extinct species and a numerical cutoff on dispersal rates (Section~\ref{sec:protocol}), the model is a piecewise-smooth flow with finitely many resets, i.e., a hybrid system \cite{di2008piecewise}. We study its dynamics far from equilibrium, without stability analysis (\SuppInf, Section~\ref{si:numerics}).

\subsection{The landscape and the bridge}\label{sec:design}

The origin is at $T_{\rm s} = \SI{15}{\celsius}$, the destination at $T_{\rm d} = \SI{10}{\celsius}$ and the \textit{bridge} between them at \Tmid, varied between 10 and \SI{24.5}{\celsius}. We classify the bridge by its effect on each consumer (Fig.~\ref{fig:schematic}a; \SuppInf, Table~\ref{tab:terms}). The bridge is a \textit{sink} for a species $i$ that cannot persist there without immigration ($q^{\rm inv}_i < 0$, Eq.~\eqref{eq:qinv}) \cite{pulliam1988sources}. Following \cite{robertson2006framework}, a sink is a \textit{trap} for a species that, through its cue or the lure, perceives the sink as better than the origin and enters it. The bridge is a \textit{behavioral barrier} for a species that does not perceive it as better than the origin and remains at the origin, whether or not the bridge is a sink for it. A bridge that consumers cross and that is not, or is no longer, a sink for them is a \textit{stepping stone} \cite{saura2014stepping}.

At $t_c$, when we connect the sites, the bridge is still empty, i.e., holds only producers. The sink criterion is the invasion growth rate of species $i$ alone on the empty bridge, with the thermal optimum of the origin,
\begin{equation}
    q^{\rm inv}_{i} = \rho(W_{i,1}, T_2)\sum_{j \in \mathcal{P}} e_{ji}\, F_{ji,2}\Big|_{B_{j,2} = B^{\star}_{j,2}} - x_{i,2},\label{eq:qinv}
\end{equation}
with $\mathcal{P}$ the producers on the bridge and $B^{\star}_{j,2}$ their equilibrium biomass. The severity of a site for a consumer is the resource density that the consumer needs to persist, divided by the carrying capacity and raised to the Hill exponent $q_h$ of Eq.~\eqref{eq:F}. It grows with temperature. At \SI{24.5}{\celsius}, it is about 34 times its value at the origin (\SuppInf, Section~\ref{si:severity}). The entry threshold $\alpha^\star_i$ is the perceived unsuitability of the empty bridge, as assessed from the origin, minus that of the origin,
\begin{equation}
    \alpha^\star_i = \lambda_{i,2|1} - \lambda_{i,1},\label{eq:dlam}
\end{equation}
and at $t_c$ species $i$ enters the bridge through the informed term only if the lure exceeds $\alpha^\star_i$ (Eq.~\eqref{eq:J_disp}). Under hunger-driven dispersal without a lure, this entry occurs only if the bridge is not a sink for the consumer, with two exceptions (\SuppInf, Section~\ref{si:landscape}).

\subsection{Protocol and response variables}\label{sec:protocol}

In the warm-up phase ($t < t_c = 10^9$~s), the sites are isolated: the foodweb assembles at the origin from all $n_S$ species, and the other sites hold only producers. At $t_c$, we remove the extinct species and connect the sites for a dispersal phase of equal length. We define one demographic time as $10^7$~s (about four months), of the order of the metabolic turnover time, $1/x_i$, of a consumer of 0.1 to 1~g at the origin. Each phase lasts 100 demographic times, about 32 years (\SuppInf, Table~\ref{tab:scales}).

We simulate all parameter combinations on the same seeds (20 or 100; \SuppInf, Table~\ref{tab:sweeps}), i.e., independently generated replicate foodwebs. Unless stated otherwise, $\xi = 0$, $\alpha_2 = 0$, $\kappa_W = 0$ and $D_0 = 10^{-7}$. We integrate with the Dormand--Prince method (\texttt{DP5}) of \texttt{OrdinaryDiffEq.jl} in Julia 1.10.9 at tolerances of $10^{-9}$ (absolute) and $10^{-6}$ (relative), and set dispersal rates below a cutoff $c = 10^{-16}$~s$^{-1}$ to zero (\SuppInf, Section~\ref{si:numerics}).

Response variables use the consumer biomasses $B_{i,k}$ averaged over the last 20\,\% of the dispersal phase. A consumer is \emph{present} at a site if $B_{i,k} > 10^{-6}$. A consumer is \emph{established} at a site if it is still present at the origin and $B_{i,k} > 0.1\, B_{i,1}$, a tenth of its origin biomass. We denote by $n_{\rm warm}$ the number of consumers alive at the origin at $t_c$, i.e., at the end of the warm-up phase (median 34 per seed). The \emph{rescued fraction} is the number of consumers established at the destination divided by $n_{\rm warm}$. A consumer that disappears from the origin is thus not counted as rescued, even if it is present at the destination; such consumers are fewer than $0.2\,\%$ of all consumers (\SuppInf, Section~\ref{si:vars}). We call this colonization of the destination \emph{spatial rescue}. One consumer corresponds to about $0.03$, and we do not interpret smaller differences. The \emph{$B_{\rm src}$ ratio} is the total consumer biomass at the origin, $B_{\rm src} = \sum_i B_{i,1}$, divided by its value in the same seed with the varied parameter at its default value. The \emph{cost} is one minus this ratio, i.e., the fraction of consumer biomass that the origin loses. We compare within seeds and report medians across seeds.
\section{Results}

\subsection{Under hunger-driven dispersal, the sink acts as a behavioral barrier}\label{sec:hunger}

We first consider informed dispersal only ($\xi = 0$) without thermal adaptation ($\kappa_W = 0$), and vary the bridge temperature \Tmid and the lure $\alpha_2$ in the hunger, fear and mixed scenarios (Fig.~\ref{fig:Figure_2}). The sink fraction, i.e., the fraction of the origin's consumers for which the bridge is a sink, grows with the bridge temperature above the origin temperature (Fig.~\ref{fig:Figure_1}e). In the fear and mixed scenarios, the median entry threshold is negative at every bridge temperature, i.e., most consumers perceive the predator-free bridge as better than the origin (Fig.~\ref{fig:Figure_1}f; \SuppInf, Section~\ref{si:switch}). In the hunger scenario, it is negative only below about \SI{20}{\celsius} (Fig.~\ref{fig:Figure_1}f). Without a lure, a bridge warmer than about \SI{20}{\celsius} is therefore, for most consumers, a behavioral barrier in the hunger scenario and, if they cannot persist on it, a trap in the fear scenario.

On a bridge colder than about \SI{20}{\celsius}, most consumers in the hunger scenario need no lure to enter it (Fig.~\ref{fig:Figure_1}f), yet only half to two-thirds of the consumers establish at the destination (Fig.~\ref{fig:Figure_2}a; \SuppInf, Section~\ref{si:switch}). At $\Tmid = \SI{23.8}{\celsius}$ without a lure, the rescued fraction is $0.11$ in the hunger scenario, compared with $0.45$ in the fear scenario and $0.56$ in the mixed scenario (Fig.~\ref{fig:Figure_2}b).

\subsection{With a lure or under fear-driven dispersal, the sink acts as a trap, at a biomass cost to the origin}\label{sec:trap}

\begin{figure}[!htb]
    \centering
    \includegraphics[width=\textwidth]{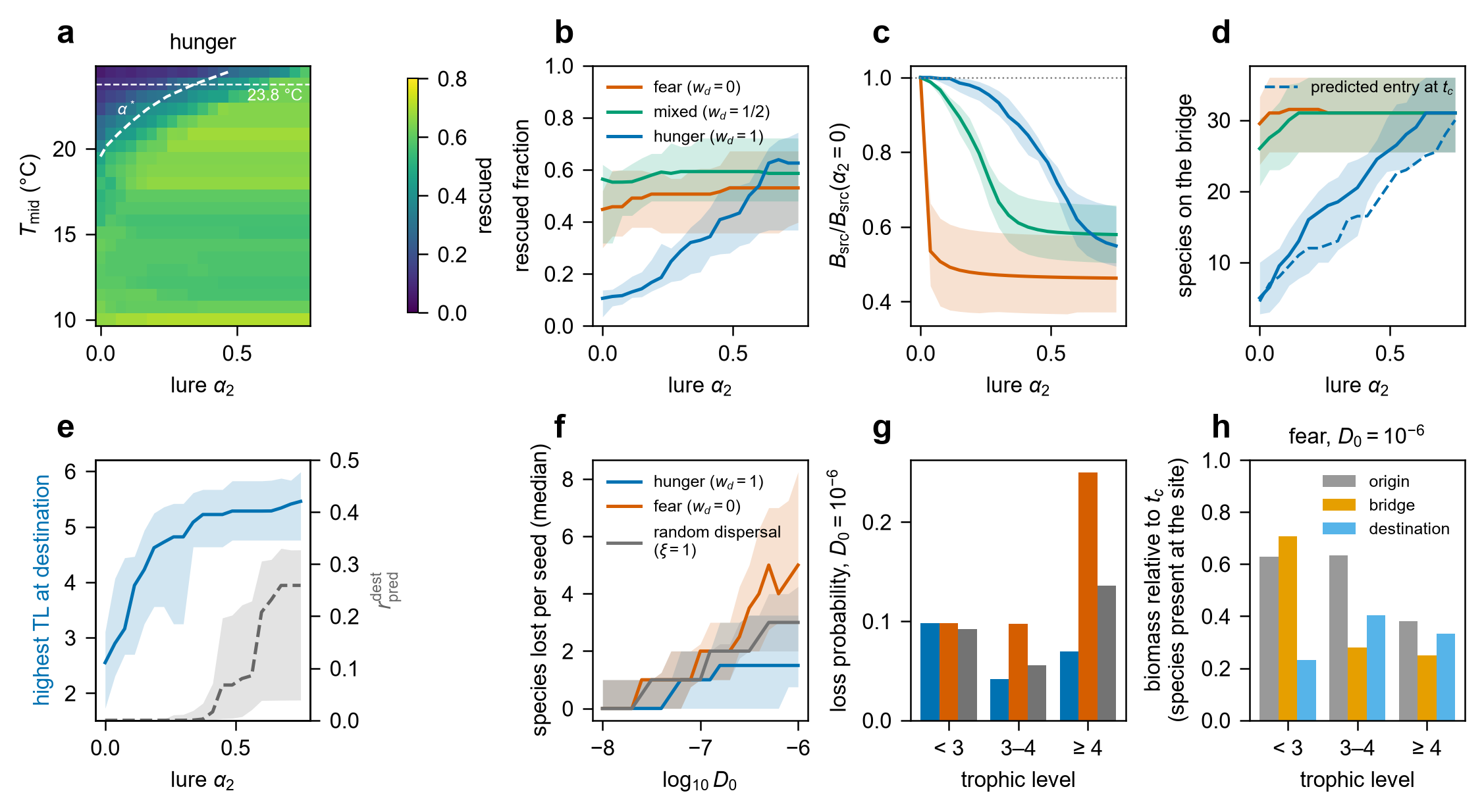}
    \caption{\textbf{Under hunger-driven dispersal, the consumers that do not enter the sink also do not reach the destination beyond it.} \textbf{a.} Rescued fraction in the hunger scenario against the lure $\alpha_2$ and the bridge temperature \Tmid. Horizontal dashed line: $\Tmid = \SI{23.8}{\celsius}$ (panels b--e). Curved dashed line ($\alpha^\star$): the median entry threshold (Fig.~\ref{fig:Figure_1}f). \textbf{b--d.} Fear, mixed and hunger scenarios against the lure: rescued fraction (b), $B_{\rm src}$ ratio (c) and number of consumers present on the bridge (d). Dashed in d: the number of consumers with $\alpha^\star_i < \alpha_2$ in the hunger scenario. \textbf{e.} Hunger scenario: highest trophic level established at the destination (solid, left axis) and predators' biomass there relative to the origin, $r^{\rm dest}_{\rm pred}$ (dashed, right axis). \textbf{f.} Species lost per seed against $D_0$ ($\Tmid = \SI{24}{\celsius}$, $\alpha_2 = 0$) in the hunger and fear scenarios and under pure random dispersal ($\xi = 1$). \textbf{g.} Probability of loss by trophic level for the same three cases at $D_0 = 10^{-6}$, over the consumers alive at $t_c$. \textbf{h.} Biomass at the end relative to the consumer's biomass at the origin at $t_c$, by trophic level, median over the consumers present at each site (fear scenario, $D_0 = 10^{-6}$). Panel a: medians over 20 seeds. Lines and shading in b--f: medians and interquartile ranges over these seeds. Panels g and h pool the consumers of the 20 seeds.}
\label{fig:Figure_2}
\end{figure}

In the hunger scenario, a consumer enters the bridge once the lure exceeds its entry threshold $\alpha^\star_i$. This threshold is computed at $t_c$ and depends on neither the half-saturation $u_0$ nor the dispersal ability $D_0$ (\SuppInf, Section~\ref{si:landscape}). At $\Tmid = \SI{23.8}{\celsius}$, the number of consumers present on the bridge differs from the number with $\alpha^\star_i < \alpha_2$ by a median of three consumers over lure values and seeds (Fig.~\ref{fig:Figure_2}d, dashed). The rescued fraction rises at larger lures than those at which consumers enter the bridge (Fig.~\ref{fig:Figure_2}b,d; \SuppInf, Fig.~\ref{fig:S_entry}c). A consumer on the bridge must still establish at the destination, and a predator, i.e., a consumer at trophic level 3 or higher (producers are at level 0 and herbivores at level 1), establishes only after its prey. As the lure increases to $\alpha_2 = 0.75$ at this bridge temperature, the rescued fraction of the hunger scenario reaches $0.63$ (Fig.~\ref{fig:Figure_2}b), and the highest trophic level established at the destination rises from 2.6 to 5.5 (Fig.~\ref{fig:Figure_2}e). The predators then hold a quarter of their origin biomass there (Fig.~\ref{fig:Figure_2}e), and the origin retains 55\,\% of its consumer biomass (Fig.~\ref{fig:Figure_2}c).

In the fear scenario at $\Tmid = \SI{23.8}{\celsius}$, a lure of $\alpha_2 = 0.75$ raises the rescued fraction only from 0.45 to 0.53, while the origin retains 46\,\% of its consumer biomass. In the mixed scenario, the median rescued fraction increases by only 0.02, while the origin retains 58\,\% (Fig.~\ref{fig:Figure_2}b,c).

We also raise the dispersal ability $D_0$, at $\Tmid = \SI{24}{\celsius}$ without a lure (\SuppInf, Section~\ref{si:D0}). Species lost are the consumers alive at $t_c$ that are present at no site at the end of the dispersal phase. At the default $D_0 = 10^{-7}$, one species is lost per seed in the hunger scenario, and two in the fear scenario (Fig.~\ref{fig:Figure_2}f). At $D_0 = 10^{-6}$, the loss probability of the top predators (trophic level 4 or higher) is $0.25$ in the fear scenario, $0.07$ in the hunger scenario and $0.14$ under pure random dispersal ($\xi = 1$; Fig.~\ref{fig:Figure_2}g). In the fear scenario at this $D_0$, the prey (trophic level below 3) retain at the origin about two-thirds of the biomass that they had there at $t_c$. Their biomass on the bridge is $0.7$ of that biomass at $t_c$ (Fig.~\ref{fig:Figure_2}h). The top predators that remain at the origin keep about $0.4$ of their biomass at $t_c$, and the biomass of those on the bridge is $0.25$ of their origin biomass at $t_c$ (Fig.~\ref{fig:Figure_2}h).

\subsection{A small share of random dispersal restores most of the spatial rescue with negligible biomass loss}
\label{sec:passive}

\begin{figure}[!htb]
    \centering
    \includegraphics[width=\textwidth]{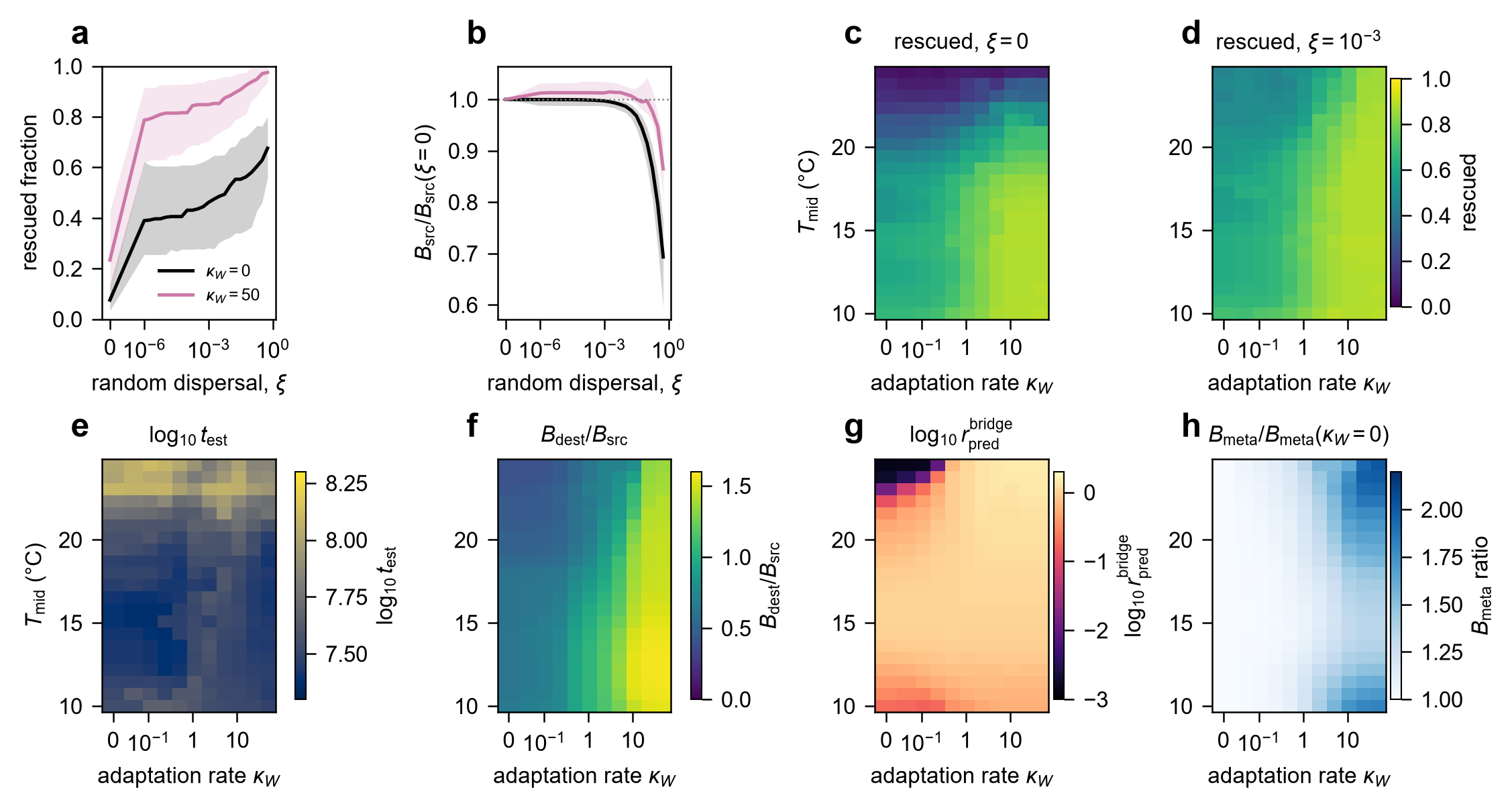}
    \caption{\textbf{A small share of random dispersal restores most of the spatial rescue with negligible biomass loss, and thermal adaptation turns the sink into a stepping stone for the consumers that enter it.} Hunger scenario without a lure. \textbf{a, b.} Rescued fraction (a) and $B_{\rm src}$ ratio relative to $\xi = 0$ (b) against the share of random dispersal, $\xi$, at $\Tmid = \SI{24}{\celsius}$, without ($\kappa_W = 0$) and with fast ($\kappa_W = 50$) adaptation (medians and interquartile ranges over 100 seeds). The position of the step, i.e., the abrupt increase of the rescued fraction between $\xi = 0$ and the first positive value, $10^{-6}$, is set by the numerical cutoff on the dispersal rates (\SuppInf, Fig.~\ref{fig:S_cutoff}). \textbf{c, d.} Rescued fraction against the adaptation rate $\kappa_W$ and the bridge temperature \Tmid at $\xi = 0$ (c) and $\xi = 10^{-3}$ (d). \textbf{e--h.} As d: base 10 logarithm of the establishment time in seconds (e; \SuppInf, Table~\ref{tab:terms}), destination-to-origin biomass ratio (f), base 10 logarithm of the predators' biomass on the bridge relative to the origin, $r^{\rm bridge}_{\rm pred}$ (g; 0: origin-level biomass; black: no predator on the bridge), and total consumer biomass relative to $\kappa_W = 0$ (h). Panels c--h: medians over 20 seeds.} \label{fig:Figure_4}
\end{figure}

We now add random dispersal, with share $\xi$, to the hunger scenario without a lure (Fig.~\ref{fig:Figure_4}a,b). At $\Tmid = \SI{24}{\celsius}$, the rescued fraction is $0.08$ with informed dispersal only and $0.39$ at $\xi = 10^{-6}$ (Fig.~\ref{fig:Figure_4}a). We call this abrupt increase of the rescued fraction, between $\xi = 0$ and the smallest positive $\xi$, the step. Above the step, the rescued fraction grows slowly, to $0.46$ at $\xi = 10^{-3}$, and faster at larger $\xi$ (Fig.~\ref{fig:Figure_4}a). For $\xi \geq 10^{-6}$, a longer dispersal phase would not change these values, because the consumers that establish do so within the dispersal phase (\SuppInf, Fig.~\ref{fig:S_timing}b,c). For comparison, with a bridge as cold as the destination (\SI{10}{\celsius}), about two-thirds of the consumers establish at the destination, with informed dispersal only (Fig.~\ref{fig:Figure_2}a) and at $\xi = 10^{-3}$ (Fig.~\ref{fig:Figure_4}d; \SuppInf, Section~\ref{si:sweeps}).

Dispersal rates below the cutoff $c = 10^{-16}$~s$^{-1}$ are set to zero (Section~\ref{sec:protocol}). This cutoff is seven orders of magnitude below the maximal dispersal rate of a consumer of 1~g, $D_0 M_i^{1/4}/d = 10^{-9}$~s$^{-1}$. A consumer crosses the bridge through random dispersal alone only if $\xi D_0 M_i^{1/4}/d \geq c$, i.e., if $\xi \geq 10^{-7}$ for this consumer. Changing $c$ shifts the step by the same factor and leaves the rescued fraction above it unchanged (\SuppInf, Fig.~\ref{fig:S_cutoff}). The position of the step is therefore numerical and is not a dynamical threshold. A smaller cutoff reveals a slow decrease of the rescued fraction toward smaller $\xi$ (a slow tail; \SuppInf, Section~\ref{si:cutoff}). We use the working value $\xi = 10^{-3}$, more than three orders of magnitude above the position of the step. In terms of whole individuals, spatial rescue at $\xi = 10^{-6}$ would need origin populations a thousand times larger than at $\xi = 10^{-3}$ (\SuppInf, Section~\ref{si:propagules}).

At $\xi = 10^{-3}$ without thermal adaptation, the consumer biomass at the origin differs by at most $0.3\,\%$ from its value with informed dispersal only (Figs.~\ref{fig:Figure_4}b and \ref{fig:Figure_5}c). The cost is about $1\,\%$ at $\xi = 10^{-2}$ and $31\,\%$ at $\xi = 10^{-1/4}$ (Fig.~\ref{fig:Figure_4}b).

\subsection{Thermal adaptation turns the sink into a stepping stone for the consumers that enter it}\label{sec:adaptation}

We then vary the rate of thermal adaptation, $\kappa_W$, and the bridge temperature, at $\xi = 0$ and $\xi = 10^{-3}$, still in the hunger scenario without a lure (Fig.~\ref{fig:Figure_4}c--h). With informed dispersal only, the rescued fraction increases with the adaptation rate to a plateau (Fig.~\ref{fig:Figure_4}c). At the warmest bridge, \SI{24.5}{\celsius}, it stays close to its value without adaptation (Fig.~\ref{fig:Figure_4}c; \SuppInf, Section~\ref{si:sweeps}), because few consumers enter this bridge, so few can adapt there. With $\xi = 10^{-3}$, the rescued fraction at the warmest bridge temperatures increases from about $0.45$ to about $0.85$ (Fig.~\ref{fig:Figure_4}d). Without adaptation, the producers of a warm bridge also lose thermal performance during the dispersal phase, because propagules from the colder sites lower their thermal optimum (\SuppInf, Section~\ref{si:rho}). Part of the gain with fast adaptation may therefore come from the producers of the bridge.

At $\xi = 10^{-3}$, the establishment time at the destination, which is longest at the warmest bridges, shortens there, unevenly, as the adaptation rate increases (Fig.~\ref{fig:Figure_4}e; \SuppInf, Section~\ref{si:timing}). Fast adaptation raises the destination-to-origin biomass ratio above one at every bridge temperature (Fig.~\ref{fig:Figure_4}f). Predators, absent from a bridge at \SI{24.5}{\celsius} without adaptation, hold origin-level biomass on it for adaptation rates of $\kappa_W \approx 1$ and higher, i.e., the bridge becomes a home for them (Fig.~\ref{fig:Figure_4}g). With fast adaptation, the cost at $\xi = 10^{-1/4}$ falls from 31 to 14\,\% (Fig.~\ref{fig:Figure_4}b). The total consumer biomass of the three sites, $B_{\rm meta}$, roughly doubles with fast adaptation, with a bridge at \SI{10}{\celsius} as with a bridge at \SI{24.5}{\celsius} (Fig.~\ref{fig:Figure_4}h). Part of this gain therefore comes from adaptation to the landscape as a whole.

\subsection{The lure and random dispersal are substitutes, and random dispersal costs the origin far less biomass}

\begin{figure}[!htb]
    \centering
    \includegraphics[width=\textwidth]{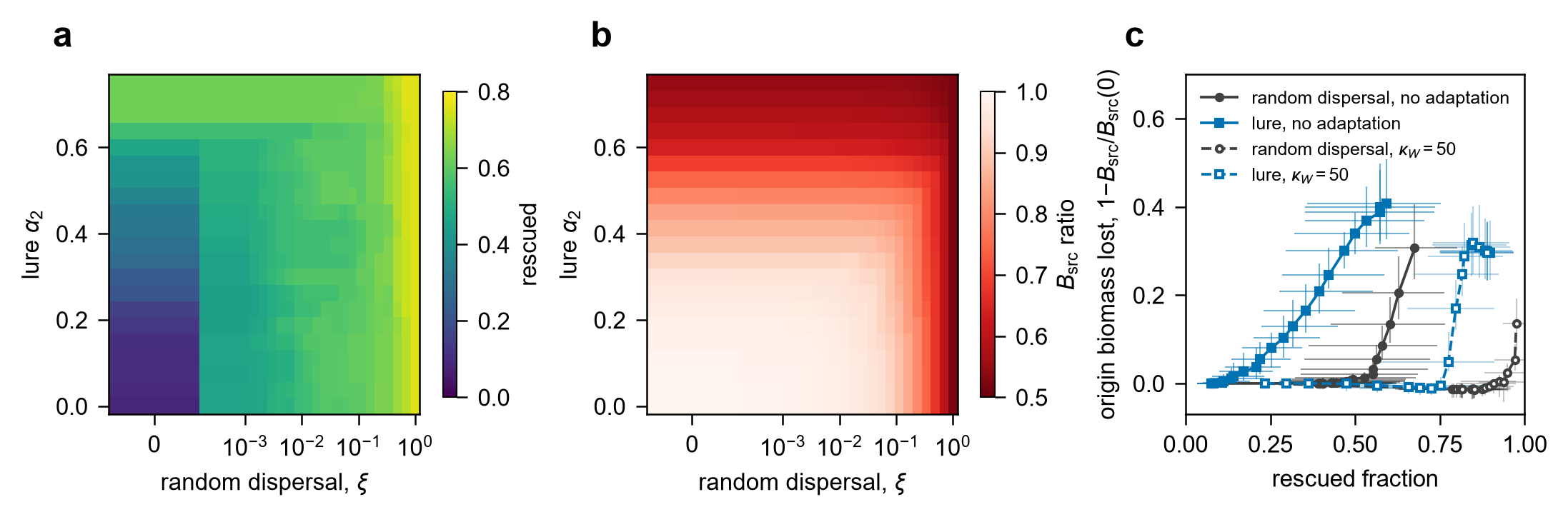}
    \caption{\textbf{The lure and random dispersal are substitutes, but at a rescued fraction of 0.46, the lure costs the origin a hundred times more consumer biomass.} Hunger scenario at $\Tmid = \SI{24}{\celsius}$. \textbf{a, b.} Rescued fraction (a) and $B_{\rm src}$ ratio relative to $\xi = 0$ and $\alpha_2 = 0$ in the same seed (b) for combinations of a share of random dispersal $\xi$ and a lure $\alpha_2$, without adaptation (medians over 20 seeds). \textbf{c.} Cost to the origin against the rescued fraction for increasing share of random dispersal (circles, $\xi$ from 0 to $10^{-1/4}$) and increasing lure (squares, $\alpha_2$ from 0 to $0.75$), without (solid, filled) and with fast ($\kappa_W = 50$; dashed, open) adaptation. Medians over 100 seeds, with interquartile ranges of both coordinates as error bars.} \label{fig:Figure_5}
\end{figure}

Lastly, we combine the lure and random dispersal in the hunger scenario at $\Tmid = \SI{24}{\celsius}$ (Fig.~\ref{fig:Figure_5}). For each combination $(\xi,\alpha_2)$, the rescued fraction $R$ is close to the larger of the two rescued fractions obtained with each mechanism alone (Fig.~\ref{fig:Figure_5}a), and the $B_{\rm src}$ ratio $S$ is close to the lower of the two corresponding ratios (Fig.~\ref{fig:Figure_5}b):
\begin{equation*}
R(\xi,\alpha_2) \approx \max\{R(\xi,0),\,R(0,\alpha_2)\}, \qquad S(\xi,\alpha_2) \approx \min\{S(\xi,0),\,S(0,\alpha_2)\},
\end{equation*}
whereas the additive forms deviate more (\SuppInf, Section~\ref{si:price}). A lure added at $\xi = 10^{-3}$ thus raises the rescued fraction only if the lure alone gives a higher rescued fraction than random dispersal alone at this $\xi$. However, it costs the origin as much biomass as without random dispersal. The two mechanisms are therefore substitutes with respect to spatial rescue.

At the same rescued fraction, the two mechanisms differ in their cost to the origin (Fig.~\ref{fig:Figure_5}c), because their dispersal flux differs. With a lure, most consumers that enter the bridge leave the origin at a nearly saturated propensity, whereas with random dispersal, consumers leave at a fraction $\xi$ of the maximal dispersal rate. Without thermal adaptation, at a rescued fraction of $0.46$, random dispersal costs the origin $0.3\,\%$ of its consumer biomass and the lure $30\,\%$, a hundredfold difference (Fig.~\ref{fig:Figure_5}c). At a rescued fraction of $0.50$, the factor decreases to about thirty-five ($1\,\%$ against $34\,\%$). In each seed, we also divide the biomass that the origin loses by the number of consumers that the mechanism adds at the destination. Per rescued consumer, the lure then costs about seventy times more than random dispersal (factor 71, $95\,\%$ bootstrap interval 33 to 168; $\alpha_2 = 0.5625$ against $\xi = 10^{-3}$; \SuppInf, Section~\ref{si:price}). With fast adaptation, the cost stays near zero up to a rescued fraction of $0.75$ for the lure and about $0.93$ for random dispersal (Fig.~\ref{fig:Figure_5}c, dashed). With and without adaptation, random dispersal reaches rescued fractions as high as the lure does, at the same or a lower cost, and also higher ones (Fig.~\ref{fig:Figure_5}c).
\section{Discussion}

We asked how informed, cue-dependent dispersal may limit the ability of consumers to cross harsh bridges found along dispersal routes in metacommunities. First, the cue determines whether the warm bridge is a trap or a barrier. Under hunger-driven dispersal, most consumers enter a bridge warmer than about \SI{20}{\celsius} only with a lure, and only a few reach the destination without it, whereas under fear-driven dispersal, most consumers enter the predator-free bridge without a lure. Second, a small share of random dispersal restores most of the spatial rescue at negligible biomass cost, and fast thermal adaptation turns the sink into a stepping stone for the consumers that enter it. Third, the lure and random dispersal act as substitutes. When they are combined, the rescued fraction and the biomass cost to the origin are each approximately the larger of the two values obtained with each mechanism alone (Fig.~\ref{fig:Figure_5}a,b). Without thermal adaptation and at the same rescued fraction of $0.46$, random dispersal costs about a hundredth of the biomass that the lure costs (Fig.~\ref{fig:Figure_5}c), and about a seventieth per rescued consumer.

An ecological trap arises from a mismatch between a cue and the quality of a site \cite{robertson2006framework,robertson2016evolutionary}. The hunger cue is a measure of the quantity that makes the bridge a sink, i.e., a metabolic demand that intake cannot cover. Without a lure, consumers that follow this cue therefore do not enter such a sink through informed dispersal. Under hunger-driven dispersal, consumers also perceive a bridge with few resources as they perceive a hot bridge (\SuppInf, Section~\ref{si:k2}). Locally, hunger-driven dispersal is an ideal free rule \cite{fretwell1969territorial,cantrell2007ideal,krivan2008ideal}, although it ignores predation. The barrier is not a perceptual trap \cite{patten2010habitat}, i.e., the avoidance of a good site misperceived as poor, because the avoided site is indeed of low quality. However, a dispersal rule that only assesses the adjacent site cannot compare a sink with the better site beyond it. Under fear-driven dispersal, in contrast, consumers perceive an empty site as free of predators, and most of them enter it. In this scenario, the bridge turns into a trap for the consumers that cannot persist on it. At high dispersal rates, top predators also decline at the origin, because their prey emigrate to the predator-free bridge (Fig.~\ref{fig:Figure_2}h).

Spatial insurance depends on dispersal \cite{loreau2003biodiversity,Limberger2019}, and the mode of dispersal matters in foodwebs \cite{ye2023maintenance,mcpeek2024evolution}. In heterogeneous landscapes, fitness-dependent dispersal buffers the homogenization caused by random movement \cite{moisset2026dispersal}. Of the two departures from perfectly informed dispersal in our model, the lure is a property of the environment and moves the population into the sink at the expense of the origin. Random dispersal, in contrast, allows a very small fraction of a population to cross the bridge. This fraction then grows rapidly at the destination, where conditions are favorable (\SuppInf, Section~\ref{si:severity}). Thermal adaptation on the bridge favors evolutionary rescue \cite{klausmeier2020ecological,van2023high}. Since thermal adaptation is a strictly local process in our model, a population must enter the bridge before it can adapt to it, and random dispersal provides this entry (Fig.~\ref{fig:Figure_4}c,d). The conflict between adaptation and dispersal \cite{thompson2019conflict} can arise in our model as well: populations that adapt to the bridge persist on it (Fig.~\ref{fig:Figure_4}g) and could prevent later arrivals from establishing there, i.e., monopolize the bridge \cite{Urban2009Community}. We did not evaluate whether they do.

Earlier models of informed movement in metacommunities assume perfectly informed dispersal and address stability or persistence \cite{lawton2024interspecific,quevreux2021predator,mougi2019adaptive}. In our model, dispersal departs from perfect information by construction, through the lure and random dispersal. Under hunger-driven dispersal, a consumer that assesses only its current site crosses the bridge without a lure (\SuppInf, Section~\ref{si:uninformed}). The barrier arises from the comparison between the current site and the neighboring site. With our fear cue, predator density is part of the biotic environment that shapes dispersal, an approach similar to that of \cite{fronhofer2024evolutionary}. Hence, under fear-driven dispersal, prey emigrate from the origin while the consumers without predators remain there. A comparable asymmetry evolves under habitat selection when the fitness of the prey varies in space and time: the prey evolve a high dispersal propensity, whereas their predators evolve a low one \cite{mcpeek2024evolution}. In our model, due to the allometric scaling of dispersal, top predators have the highest dispersal rates relative to their demographic rates. Because we assume no mortality during dispersal, pure random dispersal ($\xi = 1$) distributes species losses more evenly across trophic levels, whereas in the fear scenario they concentrate at the highest trophic levels (Fig.~\ref{fig:Figure_2}g). To observe the top-down loss of species reported in \cite{ryser2019biggest} under random dispersal, our model would need to include a dispersal cost that counteracts the allometric scaling (e.g., a constant number of individuals dying in transit). 

In dynamical terms, the lure shifts the switching surface of each consumer (Section~\ref{sec:structure}), whereas random dispersal adds a small flux where the informed dispersal term is zero. A consumer $i$ that reaches the destination at a rate proportional to $\xi$ and grows there at the per capita growth rate $Q_{i,3}$ (Eq.~\eqref{eq:Q}) establishes after a time of order $Q_{i,3}^{-1}\ln(1/\xi)$. Without the numerical cutoff, the limits $\xi \to 0^+$ and $t \to \infty$ therefore do not commute. Over an unbounded dispersal phase, any $\xi > 0$ would rescue such a consumer, whereas at any finite time, a small enough $\xi$ does not. The position of the step of Fig.~\ref{fig:Figure_4}a, which the cutoff sets, is numerical. The slow tail and the dependence on the order of the limits belong to the model.

Our approach has some limitations. First, the model is deterministic and tracks biomass, whereas real emigrants arrive as whole individuals (the atto-fox problem \cite{mollison1991dependence}), and a few arrivals can be lost to demographic stochasticity \cite{ovaskainen2010stochastic}. We therefore expect the rescued fractions at small $\xi$ to be upper bounds, approached where the origin populations exceed about 1400 individuals at $\xi = 10^{-3}$ (\SuppInf, Section~\ref{si:propagules}). The rescued fractions obtained with a lure should be less affected. Second, consumers perceive the cues instantaneously and without random error, the lure is the same for all consumers, and temperature is the only environmental variable. Third, the model includes no mortality during dispersal. Such mortality should widen the cost gap between the lure and random dispersal. Fourth, the abiotic conditions at the origin stay constant, i.e., the origin does not deteriorate. The rescued fraction therefore measures only the precondition for spatial insurance, i.e., the colonization of the destination. Lastly, dispersal traits do not evolve, the adaptation rate $\kappa_W$ is the same for all species, and the allometric scaling of dispersal is uncertain \cite{straus2023macroecological}. If the maximal dispersal rate decreased with body mass (exponent $-1/4$ instead of $+1/4$), the step would remain, with a biomass loss at the origin of about 5\,\% for the warmest bridge at $\xi = 10^{-3}$. However, a large share of random dispersal would restore less spatial rescue (\SuppInf, Fig.~\ref{fig:S7}).

Real landscapes are networks with many alternative routes \cite{dickson2019circuit}, and may hold more than one sink. Along a chain of sinks, random dispersal costs almost nothing at each sink, whereas a lure costs biomass at every crossing. We expect the cost gap between the lure and random dispersal to widen with each additional sink. Future studies may depart from our simplifying assumptions by exploring foodwebs embedded in complex, realistic landscapes. Experimental validation of our theoretical expectations would be especially valuable. Our study shows that informed dispersal based strictly on accurate local information may in some cases prevent the spread of species in heterogeneous landscapes.

\section*{Data availability}
The data tables behind every figure are available on Zenodo, \url{https://doi.org/10.5281/zenodo.25262034}. 

\section*{Code availability}
\begin{sloppypar}
Code for the model is available on GitHub, \url{https://github.com/seba-contreras/dispersal_in_metacommunities}. The code and data for generating figures are available on Zenodo, \url{https://doi.org/10.5281/zenodo.25262034}.
\end{sloppypar}

\section*{Acknowledgments}
This study was funded by grant ANID/FONDECYT 1231321 to P.~M. de~E. and R.~R.-J.

\section*{Declaration of generative AI and AI-assisted technologies in the manuscript preparation process}

During the preparation of this work, the authors used Claude (Anthropic, model Fable 5.1) and Grammarly Pro to draft and edit parts of the text and for grammar checks, and Claude (Anthropic, models Opus 5 and Fable 5.1) assisted in reviewing the simulation and analysis code and in analyzing the simulation output. The authors made all scientific decisions, verified the code and every reported number, and take full responsibility for the content of this article.

\section*{Author contributions}

\noindent\textbf{S. Contreras:} Data curation, Formal analysis, Investigation, Methodology, Software, Validation, Visualization, Writing -- Original Draft, Writing -- Review \& Editing. \\
\textbf{P. Moisset de Espanés:} Conceptualization, Formal analysis, Investigation, Methodology, Project administration, Funding acquisition, Software, Supervision, Validation, Writing -- Original Draft, Writing -- Review \& Editing. \\
\textbf{R. Ramos-Jiliberto:} Conceptualization, Formal analysis, Investigation, Methodology, Project administration, Funding acquisition, Supervision, Validation, Writing -- Original Draft, Writing -- Review \& Editing.

\section*{Competing interests}
The authors declare no competing interests.

\begingroup
\linespread{1}\selectfont

\endgroup

\clearpage
\setcounter{figure}{0}\setcounter{table}{0}\setcounter{equation}{0}\setcounter{section}{0}\setcounter{footnote}{0}
\renewcommand{\thefigure}{S\arabic{figure}}
\renewcommand{\thetable}{S\arabic{table}}
\renewcommand{\theequation}{S\arabic{equation}}
\renewcommand{\thesection}{S\arabic{section}}
\renewcommand{\theHfigure}{S\arabic{figure}}
\renewcommand{\theHtable}{S\arabic{table}}
\renewcommand{\theHequation}{S\arabic{equation}}
\renewcommand{\theHsection}{S\arabic{section}}
\addtocontents{toc}{\protect\setcounter{tocdepth}{2}}

\begingroup
\linespread{1.1}\selectfont
\centering
\phantomsection\pdfbookmark[0]{Supplementary Information}{SI}
{\Large Supplementary Information for\par}
\vspace{0.7cm}
{\LARGE\bfseries Cue-dependent dispersal turns ecological sinks\\[0.25em] into traps or into barriers to spatial rescue\par}
\vspace{0.7cm}
{\large Seba Contreras, Pablo Moisset de Espan\'es, Rodrigo Ramos-Jiliberto\par}
\vspace{0.5cm}
\articleref\\[0.2em]
\url{\articledoi}\par
\vspace{0.6cm}
\rule{\textwidth}{0.4pt}\par\vspace{0.5em}
\begin{minipage}{\textwidth}
\small\linespread{1}\selectfont
\makeatletter
\section*{\normalsize Contents}
\vspace{-0.5em}
\setlength{\parskip}{0pt}
\renewcommand*\l@section{\@dottedtocline{1}{0em}{1.8em}}
\@starttoc{toc}
\makeatother
\end{minipage}\par
\vspace{0.2em}
\rule{\textwidth}{0.4pt}\par
\vspace{0.5em}
\begin{minipage}{\textwidth}
\footnotesize
Equations, figures, tables and sections without the prefix S are those of the main text. The references are listed after the main text; [57]--[61] are cited only here.
\end{minipage}\par
\endgroup
\clearpage

\section{The model in detail}

In our model, the local dynamics, the thermal performance curve, and the adaptation equation are based on \cite{moisset2026dispersal}, which extends the allometric trophic network model of \cite{gauzens2023atnr} to metacommunities whose species can adapt their thermal optima. Here we restate only the modifications and the components needed for the present results. For full methodological details, readers are referred to the original paper and its Supplementary Information, both open access. Table~\ref{tab:compare} compares the three models component by component.

\begin{table}[!htb]
    \centering
    \caption{\textbf{Components inherited from the two reference models and components new to this study.} ATNr \cite{gauzens2023atnr} provides the local foodweb dynamics, and \cite{moisset2026dispersal} the metacommunity with thermal adaptation.} \label{tab:compare}
    \small\linespread{1}\selectfont\renewcommand{\arraystretch}{1.12}
    \begin{tabular}{>{\raggedright\arraybackslash}p{0.15\textwidth}>{\raggedright\arraybackslash}p{0.19\textwidth}>{\raggedright\arraybackslash}p{0.27\textwidth}>{\raggedright\arraybackslash}p{0.29\textwidth}}\toprule
    Component & ATNr \cite{gauzens2023atnr} & Ref.~\cite{moisset2026dispersal} & This study \\\midrule
    Local dynamics & allometric trophic network: biomass equations with allometric, temperature-dependent rates & as in \cite{gauzens2023atnr}, with a type~II functional response & as in \cite{gauzens2023atnr}, with Hill exponent $q_h = 1.2$ \\
    Space & one community & random networks of 3 to 50 sites, with temperatures drawn at random around \SI{293}{K} & three sites in series at 15, \Tmid and \SI{10}{\celsius} \\
    Thermal performance and adaptation & -- & performance $\rho(W, T)$ and an optimum $W_{i,k}$ that adapts and mixes with that of immigrants & as in \cite{moisset2026dispersal} \\
    Maximal dispersal rate & -- & $D_0 M_i^{1/4}/d_{kl}$ & as in \cite{moisset2026dispersal} \\
    Propensity to leave & -- & $\beta f(Q_{i,k}) + (1 - \beta)$, with $f$ decreasing in the per capita growth rate at the site of departure & $(1 - \xi)\,g(\lambda_{i,k} - \lambda_{i,l|k} + \alpha_l) + \xi$, a comparison of the two sites, where $\xi$ corresponds to $1 - \beta$ \\
    Cues & -- & per capita growth rate $Q_{i,k}$ & hunger and fear, evaluated separately and weighted by $w_d$ \\
    Lure & -- & -- & offset $\alpha_2$ to the perceived quality of the bridge as assessed from a neighboring site \\
    Initial state & -- & every species at every site & foodweb assembled at the origin, producers only at the other sites, sites connected at $t_c$ \\
    Foodwebs & -- & niche model, 50 species, connectance 0.1 & niche model, 70 species, nominal connectance 0.25 \\
    Response variables & biomass dynamics & $\alpha$, $\beta$ and $\gamma$ diversity and total biomass at equilibrium & rescued fraction, cost to the origin, consumers lost \\
    Analysis & -- & -- & entry threshold predicted from the state at $t_c$, piecewise-smooth structure \\
    \bottomrule
    \end{tabular}
\end{table}

\subsection{Thermal performance and adaptation}\label{si:rho}

The thermal performance function $\rho(W, T)$ follows the form described in \cite{deutsch2008impacts} and parameterized by \cite{wagner2023predicting}, as specified in Eq.~4 of \cite{moisset2026dispersal}. This function is Gaussian below the optimum $W$ and parabolic above it, reaching zero at $W + \SI{10.2}{K}$, with $\rho(W, W) = 1$:
\begin{equation}
    \rho(W, T) = \begin{cases}
        \exp\left\{-\left[\dfrac{T - W}{2\sigma}\right]^2\right\}, & T \le W, \\[1.5ex]
        1 - \left[\dfrac{T - W}{10.2}\right]^2, & W < T < W + 10.2, \\[1.5ex]
        0, & T \ge W + 10.2,
    \end{cases}
    \qquad \sigma = \frac{W - 273.15}{4.1},\label{eq:rho_si}
\end{equation}
with $W$ and $T$ in kelvin. Site temperatures are converted with $T = 273 + T_{\si{\celsius}}$ (Table~\ref{tab:pars}), whereas $\sigma$ uses the 273.15 of the parameterization of \cite{wagner2023predicting}. Both conventions are those of the code.

In the example of the Methods, the bridge at \SI{24}{\celsius} corresponds to the pond warmed by the city. For a consumer with the thermal optimum of the origin site, \SI{15}{\celsius}, the conversion efficiency falls there to about a fifth of its value at the optimum, while its metabolic demand is higher than at the origin. At the destination, at \SI{10}{\celsius}, its thermal performance is $\rho = 0.62$, and its metabolic demand is lower. As in \cite{moisset2026dispersal}, $W_{i,k}$ is a trait of the local population, and its change can stand for evolution or for plastic acclimation. Urban populations of the water flea \textit{Daphnia magna}, for instance, have evolved a higher heat tolerance than rural ones \cite{brans2017heat}. At each site $k$, the thermal optimum $W_{i,k}$ of species $i$ adapts to the local temperature $T_k$ along the fitness gradient, i.e., in the direction that increases the per capita growth rate of the species. It also mixes with the optima $W_{i,l}$ of the individuals that arrive from neighboring sites,
\begin{align}
\dot{W}_{i,k} &= \kappa_W\, s_{i,k,\epsilon}(W_{i,k},\varphi_{i,k})\,\varphi_{i,k} +\frac{1}{B_{i,k}} \sum_l \left(W_{i,l}-W_{i,k}\right) D_{i,lk}B_{i,l}, \qquad \varphi_{i,k} = \frac{\partial Q_{i,k}}{\partial W_{i,k}}, \label{eqn:W_adaptation}
\end{align}
where $\kappa_W$ is the adaptation rate (the same for all species), and $s_{i,k,\epsilon}$ keeps $W_{i,k}$ within $[W^{\min}, W^{\max}]$. The mixing term also acts with $\kappa_W = 0$, and on the producers, whose optima are initially the temperatures of their sites. Without adaptation, the propagules that arrive from the neighboring sites therefore shift the thermal optimum of the producers during the dispersal phase. At the warmest bridge ($\Tmid = \SI{24.5}{\celsius}$, hunger scenario, no lure), the thermal performance of the producers on the bridge, weighted by their biomass, is $0.15$ at the end of the dispersal phase (median over 20 seeds; interquartile range $0.08$ to $0.27$), compared with $1$ at $t_c$. It is $0.30$ at \SI{23.8}{\celsius} and $0.93$ at \SI{17.25}{\celsius}. As in \cite{moisset2026dispersal}, adaptation changes only the thermal optimum and, through the optimum, the thermal performance $\rho$. The Arrhenius rates, including the metabolic rate $x_{i,k}$ (the maintenance cost or metabolic demand of a consumer), depend on the local temperature, regardless of $W_{i,k}$. The fitness gradient $\varphi_{i,k}$ is the derivative of $\rho$ multiplied by the growth of a producer or the intake of a consumer (see Eq.~7 of the original paper). The tapering factor $s_{i,k,\epsilon}$ linearly reduces adaptation over a fraction $\epsilon = 0.1$ of the interval $[W^{\min}, W^{\max}] = [270, 315]$~K at both ends. It acts only in the direction leading out of bounds, so that the approach toward the bounds is smooth (see Eqs.~14 and 15 of the Supplementary Information of the original paper). The mixing term follows Richmann's law of mixtures, yielding a biomass-weighted average of the resident optimum and the optima of incoming biomass, as derived in Section~1.1 of that Supplementary Information.

For producers, $\hat{r}_{i,k} G_{i,k}$ replaces the feeding sum in the per capita growth rate $Q_{i,k}$ of Eq.~\eqref{eq:Q}, and their $Q_{i,k}$ is needed only to compute thermal adaptation. Their fitness gradient is taken with the magnitude of $G_{i,k}$, so that the optimum always moves toward higher thermal performance.

\subsection{Foodwebs and parameters}\label{si:pars}

Each seed represents an independent foodweb of $n_S = 70$ species, generated using the niche model of \cite{williams2000simple} with nominal connectance $C = 0.25$, restricted to prey of lower niche value (no cannibalism and no loops). Body masses, allometric rates, and their temperature dependencies follow \cite{gauzens2023atnr}, based on \cite{binzer2016interactive}, with the values of Table~\ref{tab:pars}. These coincide with Supplementary Table~1 of \cite{moisset2026dispersal} except for the sign convention of the activation energies, the base mass $m_0 = 10^{-2}$~g (producers have this mass up to the mass noise), and the Hill exponent of the functional response ($q_h = 1.2$). This exponent gives prey a refuge at low density. Producers, i.e., species without prey, have $x_{i,k} = 0$, and consumers have $\hat{r}_{i,k} = 0$. A site factor $k_k = (1, k_2, 1)$ multiplies the carrying capacity at the origin, the bridge, and the destination, with no additional random factor.

All species share the dispersal ability $D_0$. The maximal dispersal rate $D^\star_i/d_{kl}$, with $D^\star_i = D_0 M_i^{1/4}$, grows with body mass $M_i$, as dispersal ability does across taxa \cite{ortiz2023scaling,straus2023macroecological}. The scaling exponent is a modeling choice, and Fig.~\ref{fig:S7} gives the results with the exponent $-1/4$. Since metabolic rates scale as $M_i^{-0.31}$, the maximal dispersal rate relative to the metabolic rate grows as $M_i^{0.56}$ and is highest for the top predators. Only $D_0/d_{kl}$ enters the model, so the unit of length is arbitrary. We chose $d_{kl} = 100$ so that the parameter ranges that we explore stay within the orders of magnitude of \cite{moisset2026dispersal}. Producers disperse at a fixed rate ($J_{i,kl} = 1$ in Eq.~\eqref{eq:J_disp}), i.e., they do not respond to environmental cues. A producer at site $k$ adds biomass to each neighboring site $l$ at rate $D_{i,kl} B_{i,k}$ without losing biomass at $k$ ($\sigma_i = 0$ in Eq.~\eqref{eq:biomass}), i.e., its propagules have negligible mass relative to the standing stock. Producer dispersal therefore adds biomass to the metacommunity, but only a small amount. At the default $D_0$, the immigration rate is about $10^{-3}$ of the intrinsic growth rate ($D_{i,lk}/\hat r_{i,k} \approx 3\times10^{-10}/3\times10^{-7}$), and the standing stock exceeds $K_{i,k}$ by that fraction. Table~\ref{tab:scales} compares the model's characteristic times. The metabolic turnover time, $1/x_i$, is the time over which the biomass of a consumer responds to a change in its intake or its losses. Since the turnover time increases with body mass as $M_i^{0.31}$, a phase spans about 80 turnover times of a consumer of 0.1~g and about 5 turnover times of a consumer of 1~kg.

\begin{table}[!htb]
    \centering
    \caption{\textbf{Parameter values.} Upper block: local dynamics, from \cite{gauzens2023atnr} as used in \cite{moisset2026dispersal}. Lower block: dispersal, adaptation, landscape, and numerics of this study. Time is in seconds, the unit of the rates of \cite{gauzens2023atnr}, and we define one demographic time as $10^7$~s. Activation energies follow the convention $\eta_p(T) = \exp[E_p (T_0 - T)/(k_B T T_0)]$, under which a negative $E_p$ means a rate that rises with temperature.} \label{tab:pars}
    \footnotesize\renewcommand{\arraystretch}{0.93}\linespread{1}\selectfont
    \begin{tabular}{@{}L{0.135\textwidth}L{0.375\textwidth}L{0.265\textwidth}L{0.15\textwidth}@{}}\toprule
    Symbol & Meaning & Value & Unit \\\midrule
    $n_S$ & species in the pool & 70 & \\
    $C$ & nominal connectance of the niche model & 0.25 & \\
    $m_0$ & base body mass (mass of a producer, up to the mass noise) & $10^{-2}$ & g \\
    $\mathcal{Z}$ & predator--prey body-mass ratio & 10 & \\
    $\omega$ & half-width of the mass noise in trophic-level units & 0.1 & \\
    $r_0$, $b_r$, $E_r$ & producer growth rate & $e^{-15.68}$, $-0.25$, $-0.84$ & s$^{-1}$, --, eV \\
    $x_0$, $b_x$, $E_x$ & metabolic rate & $e^{-16.54}$, $-0.31$, $-0.69$ & s$^{-1}$, --, eV \\
    -- & multiplier on the consumer metabolic rate & 1 & \\
    $a_0$, $b_a$, $c_a$, $E_a$ & attack rate$^{\rm a}$ (exponents: $b_a$ of the prey mass, $c_a$ of the consumer mass) & $e^{-13.1}$, $0.25$, $-0.8$, $-0.38$ & m$^2$s$^{-1}$, --, --, eV \\
    $h_0$, $b_h$, $c_h$, $E_h$ & handling time (exponents: $b_h$ of the prey mass, $c_h$ of the consumer mass) & $e^{9.66}$, $-0.45$, $0.47$, $0.26$ & s, --, --, eV \\
    $K_0$, $b_K$, $E_K$ & carrying capacity & $40$, $0.28$, $0.71$ & g m$^{-2}$, --, eV \\
    $c_0$, $E_c$ & intraspecific interference among consumers & $0.8$, $-0.65$ & g$^{-1}$m$^{2}$, eV \\
    $e_{ij}$ & conversion efficiency & 0.545 (prey is a producer), 0.906 (prey is a consumer) & \\
    $\alpha_{ij}$ & competition among producers & 1 ($i = j$), 0.2 ($i \neq j$) & \\
    $q_h$ & Hill exponent & 1.2 & \\
    $T_0$, $k_B$ & reference temperature and Boltzmann constant of the Arrhenius factors & 293, $8.617\times10^{-5}$ & K, eV K$^{-1}$ \\
    -- & thermal performance $\rho$: Gaussian width below $W$, span to zero above $W$ & $\sigma = (W - 273.15)/4.1$, 10.2 & K, K \\\midrule
    $T_{\rm s}$, $\Tmid$, $T_{\rm d}$ & site temperatures & 15, $[10, 24.5]$, 10 & \si{\celsius} \\
    $k_k$ & site factor on the carrying capacity (origin, bridge, destination) & $(1, k_2, 1)$ & \\
    $k_2$ & carrying-capacity factor of the bridge (resource capacity) & $[1/4, 4]$ & \\
    $d_{kl}$ & distance between adjacent sites & 100 & length \\
    $D_0$, $b_D$ & dispersal ability and its allometric exponent & $10^{-7}$ ($[10^{-8}, 10^{-6}]$), $1/4$ & length s$^{-1}$ g$^{-b_D}$, -- \\
    $u_0$ & half-saturation of the propensity $g$ & 0.02 ($[0.005, 0.1]$ in Fig.~\ref{fig:S_D0}) & \\
    $w_d$ & weight of hunger against fear & $\{0, 1/2, 1\}$ & \\
    $\alpha_2$ & lure of the bridge & $[0, 0.75]$ & \\
    $\xi$ & share of random dispersal & $\{0\} \cup [10^{-6}, 1]$ ($[10^{-12}, 1]$ in Fig.~\ref{fig:S_cutoff}) & \\
    $\gamma_0$, $\ell_0$ & weight of the informed term, bias of the reference (Section~\ref{si:uninformed}) & 1 ($[0, 1]$), 0 ($[-0.005, 0.005]$) & \\
    $\kappa_W$ & adaptation rate & 0, 50 ($[0.05, 50]$) & K$^2$ \\
    $W^{\min}$, $W^{\max}$, $\epsilon$ & bounds of the optimum and taper & 270, 315, 0.1 & K, K, -- \\
    $t_c$, $t_{\rm disp}$ & time at which the sites are connected (end of the warm-up phase), duration of the dispersal phase & $10^9$, $10^9$ & s \\
    $B_{i,k}(0)$ & initial biomass (origin, and producers elsewhere) & 1 & g m$^{-2}$ \\
    -- & extinction threshold on total biomass & $10^{-4}$ & g m$^{-2}$ \\
    $c$ & cutoff: dispersal rates set to zero below & $10^{-16}$ ($[10^{-19}, 10^{-12}]$ in Fig.~\ref{fig:S_cutoff}) & s$^{-1}$ \\
    -- & absolute, relative tolerance of \texttt{DP5} & $10^{-9}$, $10^{-6}$ & \\
    -- & site temperature in kelvin & $273 + T$ for a site labeled $T$~\si{\celsius} & K \\
    \bottomrule
    \end{tabular}

    \vspace{0.4em}
    \parbox{0.96\textwidth}{\footnotesize $^{\rm a}$Units as in \cite{gauzens2023atnr}. With $q_h \neq 1$ the attack rate absorbs a factor (g m$^{-2}$)$^{-q_h}$.}
    
\end{table}

\begin{table}[!htb]
    \centering
    \caption{\textbf{Characteristic times.} Rates of Table~\ref{tab:pars} at \SI{15}{\celsius} and $D_0 = 10^{-7}$, for a species of body mass $M_i$ in g. One demographic time, $\tau = 10^7$~s, is about four months, of the order of the metabolic turnover of a consumer of 0.1 to 1~g.} \label{tab:scales}
    \begin{tabular}{lll}\toprule
    Process & Time (s) & In units of $\tau$ \\\midrule
    Producer growth, $1/r_i$ ($M_i = 10^{-2}$~g) & $3.6\times10^{6}$ & $0.36$ \\
    Consumer metabolic turnover, $1/x_i$ & $2.4\times10^{7}\, M_i^{0.31}$ & $2.4\, M_i^{0.31}$ \\
    Maximal emigration toward one neighbor, $d_{kl}/D^\star_i$ & $10^{9}\, M_i^{-1/4}$ & $100\, M_i^{-1/4}$ \\
    Random emigration at $\xi = 10^{-3}$, $d_{kl}/(\xi D^\star_i)$ & $10^{12}\, M_i^{-1/4}$ & $10^{5}\, M_i^{-1/4}$ \\
    Adaptation of the optimum on the bridge & $5\times10^{8}/\kappa_W$ & $50/\kappa_W$ \\
    Each phase & $10^{9}$ & $100$ \\
    \bottomrule
    \end{tabular}
\end{table}

\subsection{Why a warm bridge is a sink}\label{si:severity}

Here we show why a warm bridge is a demographic sink. Metabolic demand and attack rate rise with temperature, whereas carrying capacity and thermal performance fall. Consider a consumer $i$ that feeds on a single resource at density $R$ and has no predators. Without handling time and interference, the invasion criterion $Q_{i} > 0$ requires $R > R_i^\star = \left[x_i/(\rho\, e\, a_i)\right]^{1/q_h}$. The resource cannot exceed its carrying capacity $K$, so the consumer persists only if its severity, $S_i = (R_i^\star/K)^{q_h} = x_i/(\rho\, e\, a_i K^{q_h})$, is below one. With the Arrhenius dependence of $x$, $a$ and $K$ stated in the Methods and the thermal performance $\rho$ of Section~\ref{si:rho}, the severity at a site of temperature $T$ relative to the origin, at $T_{\rm s}$, is
\begin{equation}
    \frac{S_i(T)}{S_i(T_{\rm s})} = \frac{\rho(T_{\rm s})}{\rho(T)}\exp\left[\left(E_x - E_a - q_h E_K\right)\frac{T_{\rm s} - T}{k_B\, T\, T_{\rm s}}\right],\label{eq:severity}
\end{equation}
where $E_x - E_a - q_h E_K = -1.16$~eV, so that the severity rises with temperature. Relative to the origin, it is $0.7$ at \SI{10}{\celsius}, $2.9$ at \SI{20}{\celsius}, and $34$ at \SI{24.5}{\celsius}. At temperatures below that of the origin, the decrease in metabolic demand outweighs the loss of thermal performance, so the destination is less severe than the origin.

\subsection{The perceived unsuitability and the two criteria in detail}\label{si:landscape}

We normalize each cue with the metabolic rate $x_{i,k}$ to make the cues comparable across consumers, which maps each cue onto the interval from zero to one (Eq.~\eqref{eq:ell}). This rate is strictly positive for every consumer, so the perceived unsuitability of Eq.~\eqref{eq:lambda} lies in $(-1/2, 1/2]$ in the hunger scenario, $[0, 1)$ in the fear scenario and $(-1/4, 3/4)$ in the mixed one. Only differences of $\lambda$ enter the dispersal rule, so the offset $-1/2$ has no dynamical effect: it sets $\lambda = 0$ where intake balances maintenance. Negative values of $\lambda$ mean a favorable site. Differences in perceived unsuitability between two sites lie in $(-1, 1)$, and the lure is measured on the same scale.

Consumers perceive the cues of the adjacent site only, i.e., the perceptual range spans one site \cite{lima1996towards}. The perceived unsuitability $\lambda_{i,l|k}$ of site $l$ as assessed from site $k$ by species $i$ is Eq.~\eqref{eq:lambda} evaluated with the biomasses of site $l$, except the biomass of the species itself in the fear term, which is its current density $B_{i,k}$. It uses the species' thermal optimum at $k$, $W_{i,k}$, which enters the hunger term through $\rho(W_{i,k}, T_l)$, applied to the prey biomasses at site $l$. Under fear-driven dispersal, species $i$ at site $k$ thus perceives the predation risk of a neighboring site $l$ as the per capita loss that it would suffer there at its current density $B_{i,k}$,
\begin{equation}
    \tilde Q^{\rm pred}_{i,l|k}=\sum_j \frac{a_{ij,l}B_{j,l}B_{i,k}^{q_h-1}}{1+c_{j,l}B_{j,l}+\sum_m h_{mj,l}a_{mj,l}B_{m,l}^{q_h}},\qquad \ell^{\rm fear}_{i,l|k}=\frac{\tilde Q^{\rm pred}_{i,l|k}}{\tilde Q^{\rm pred}_{i,l|k}+x_{i,l}},\label{eq:Qtilde}
\end{equation}
where $\ell^{\rm fear}_{i,l|k}$ is the fear term of $\lambda_{i,l|k}$. The denominator describes the satiation of the predators, which is evaluated at site $l$. For $l = k$, $\tilde Q^{\rm pred}_{i,l|k}$ equals $Q^{\rm pred}_{i,k}$ of Eq.~\eqref{eq:Q}. This perceived loss is positive where predators of species $i$ are present at site $l$, and zero otherwise. The alternative, which an earlier version of the model used, is to evaluate the fear term at the density of species $i$ at site $l$. In that case, the refuge that $q_h = 1.2$ gives rare prey would make species $i$ perceive a site where it is absent or rare as free of predators. We exclude this refuge from the perceived risk, because the refuge lowers the predation that a rare species actually suffers and does not indicate that predators are absent. The two versions of the fear term coincide at $t_c$, when the bridge holds no predators. After $t_c$, the rescued fractions of the fear and mixed scenarios differ between the two versions by about 0.06 (medians over the planes of lure and bridge temperature of the sweep of Fig.~\ref{fig:Figure_2}a--e, up to 0.15 in a cell), whereas the $B_{\rm src}$ ratio does not change. Our fear cue acts on dispersal only and differs from the fear effect on prey reproduction in predator--prey models \cite{wang2016modelling}.

In Eq.~\eqref{eq:J_disp}, $u_0$ sets how fast a consumer leaves once it perceives the neighboring site as better. The decision itself, i.e., the sign of the argument of $g$, does not depend on this parameter, and neither does the entry threshold $\alpha^\star_i$. The entry threshold is determined only by the state of the sites at $t_c$. Since the sites are isolated before $t_c$, it also does not depend on the dispersal ability $D_0$, which, like $u_0$, sets only the dispersal flux. Close to the threshold, $g(u) \approx u/u_0$, so the flux depends on $D_0/u_0$ only, and the two orders of magnitude of $D_0$ in Fig.~\ref{fig:S_D0}a correspond to two orders of magnitude of $u_0$. When $u_0$ itself varies from 0.005 to 0.1, the rescued fraction rises at nearly the same lure, whereas the cost of the lure grows as $u_0$ decreases (Fig.~\ref{fig:S_D0}c,f). Far from the threshold, $g$ saturates. Under fear-driven dispersal, consumers perceive the empty bridge as better than the origin by about $0.8$ (Fig.~\ref{fig:Figure_1}f), and $g(0.8) \geq 8/9$ for every $u_0 \leq 0.1$. This value holds for the consumers with predators at the origin, for which the informed term $g$ is therefore saturated without a lure. For every such consumer, the entry threshold is negative at every bridge temperature, because the empty bridge holds no predators. The consumers without predators perceive the empty bridge as equal to the origin. They do not leave their current site without a lure, and with informed dispersal only their propensity to enter the bridge is $g(\alpha_2)$. These consumers are few. In the fear scenario, the lure moves consumer biomass from the origin to the bridge (Section~\ref{sec:trap}), and its biomass cost comes from these consumers and from the consumers that follow them.

The lure $\alpha_l$ enters only the propensity to move into site $l$. With $\alpha = (0, \alpha_2, 0)$, it acts on dispersal into the bridge from the origin and from the destination. It does not change how a consumer on the bridge perceives the bridge, i.e., it does not retain consumers there, and it adds no resources to the site. The share of random dispersal ranges from purely informed dispersal ($\xi = 0$) to pure random dispersal ($\xi = 1$). It is the same toward each neighbor, and at $\xi = 1$, consumers diffuse at rate $D^\star_i/d_{kl}$.

The derivation of Section~\ref{si:severity} considers a consumer alone on the empty bridge, which holds no predators at $t_c$. Likewise, the sink criterion of Eq.~\eqref{eq:qinv} excludes predation, which enters only the perceived unsuitability. The sink criterion is the eigenvalue, in the direction of species $i$, of the empty bridge at its producer equilibrium, for an invader with its origin optimum. In terms of severity, the bridge is a sink for the consumers whose severity at the origin exceeds the inverse of the factor of Eq.~\eqref{eq:severity}, i.e., those for which the increase in severity on the bridge raises the severity above one. The sink fraction is the share of the origin's consumers for which the bridge is a sink (Fig.~\ref{fig:Figure_1}e),
\begin{equation}
    f_{\rm sink} = \frac{1}{|\mathcal{C}_1|}\sum_{i \in \mathcal{C}_1} \mathcal{H}\!\left(-q^{\rm inv}_{i}\right),\label{eq:fsink}
\end{equation}
with $\mathcal{C}_1$ the consumers alive at the origin at $t_c$ ($|\mathcal{C}_1| = n_{\rm warm}$, Section~\ref{sec:protocol}). Consumers without producer prey have $q^{\rm inv}_i = -x_{i,2}$ on the empty bridge. These consumers can colonize the bridge only after their prey, and they set the minimum of $f_{\rm sink}$, about 0.1 at the coldest bridge (Fig.~\ref{fig:Figure_1}e). Under hunger-driven dispersal, they perceive the empty bridge as maximally unfavorable and do not enter it unless the lure exceeds their entry threshold (median 0.81).

Under hunger-driven dispersal, a consumer with producer prey perceives the empty bridge as better than the origin only if its ratio of intake to maintenance on the bridge exceeds its ratio at the origin. At equilibrium at the origin, where the foodweb has assembled, this ratio is at least one. Hence, at $t_c$, while the bridge is still empty, and without a lure, a consumer that follows the hunger cue does not enter a sink through the informed term, i.e., $\alpha^\star_i < 0$ implies $q^{\rm inv}_i > 0$. This implication holds exactly if the consumers at the origin are at equilibrium at $t_c$. Over the 21 bridge temperatures and 20 seeds that we simulate, the only two exceptions are consumers whose intake is below their maintenance at $t_c$. Consumers that follow the hunger cue also stay out of a bridge that they perceive as worse than the origin, even if they could persist on this bridge.

\subsubsection{The mixed scenario}\label{si:switch}

\begin{figure}[!htb]
    \centering
    \includegraphics[width=0.75\textwidth]{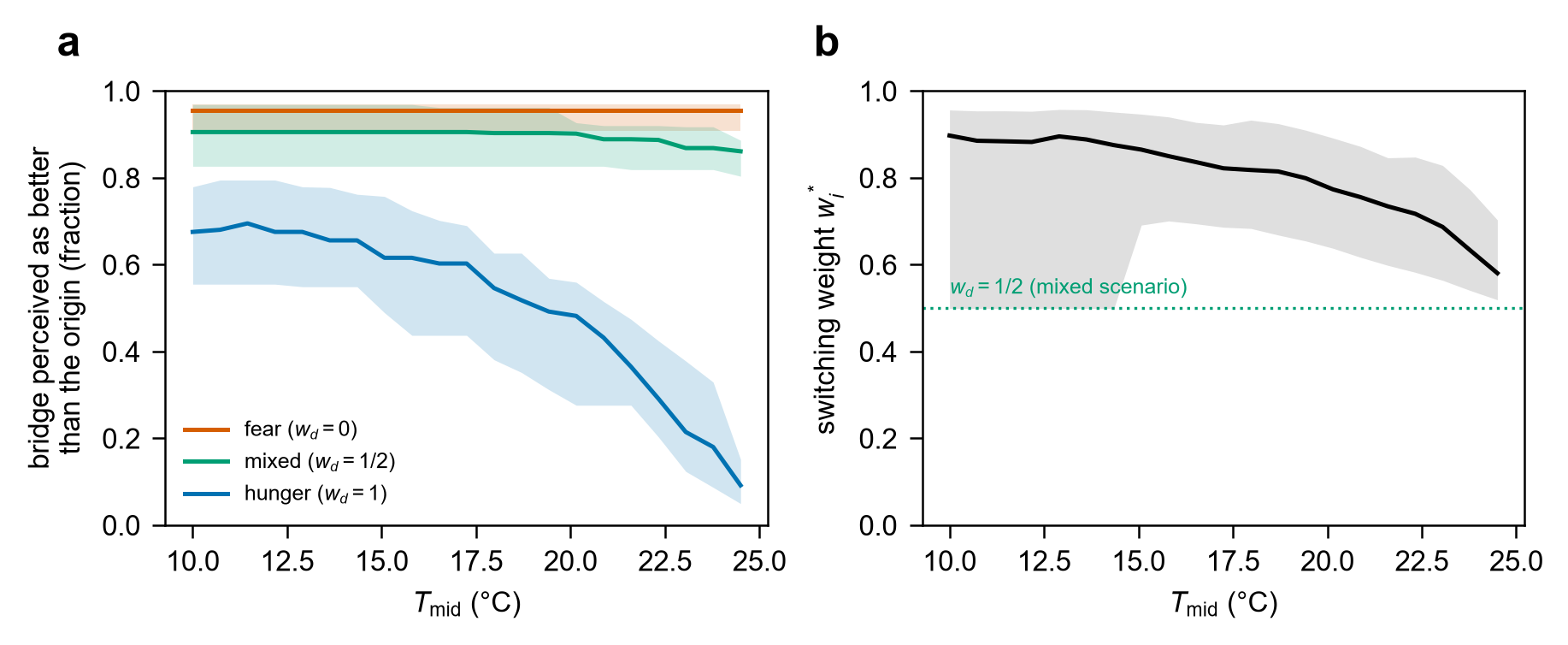}
    \caption{\textbf{In the mixed scenario, most consumers perceive the warm bridge as they do in the fear scenario.} \textbf{a.} Fraction of the consumers of a seed that perceive the empty bridge as better than the origin at $t_c$ ($\lambda_{i,2|1} - \lambda_{i,1} < 0$), in the three scenarios at $\alpha_2 = 0$, over 20 seeds. \textbf{b.} Switching weight $w^\star_i$ of the consumers for which fear and hunger disagree, over consumers and seeds. Both panels: against the bridge temperature \Tmid. Medians and interquartile ranges. Dotted line: the mixed scenario, $w_d = 1/2$.} \label{fig:S_switch}
\end{figure}

At $t_c$, the difference in perceived unsuitability between the empty bridge and the origin is linear in $w_d$, $\lambda_{i,2|1} - \lambda_{i,1} = w_d \Delta^{\rm h}_i + (1 - w_d)\Delta^{\rm f}_i$, where $\Delta^{\rm h}_i$ and $\Delta^{\rm f}_i$ are its values in the hunger and fear scenarios. Each consumer for which the two cues disagree ($\Delta^{\rm f}_i < 0 < \Delta^{\rm h}_i$) therefore has a switching weight $w^\star_i = \Delta^{\rm f}_i/(\Delta^{\rm f}_i - \Delta^{\rm h}_i)$, above which the consumer no longer perceives the bridge as better than the origin. The median switching weight falls from 0.90 at \SI{10}{\celsius} to 0.58 at \SI{24.5}{\celsius}, with a lower quartile of 0.52 there (Fig.~\ref{fig:S_switch}b). In the mixed scenario, 86 to 91\,\% of the consumers perceive the bridge as better than the origin (median over seeds, as the other shares of this paragraph), close to the 96\,\% in the fear scenario. Under hunger-driven dispersal, 68\,\% of the consumers do so at \SI{10}{\celsius} and 9\,\% at \SI{24.5}{\celsius} (Fig.~\ref{fig:S_switch}a).

Even when the bridge is colder than about \SI{20}{\celsius}, only half to two-thirds of the consumers of the hunger scenario establish at the destination within the dispersal phase (Fig.~\ref{fig:Figure_2}a), probably for two reasons. First, under hunger-driven dispersal, a consumer that keeps the thermal optimum of the origin perceives a site that is \SI{5}{\celsius} colder as only marginally better (Fig.~\ref{fig:Figure_1}f), and about a third of the consumers, i.e., those outside the 68\,\% above, do not perceive this site as better. Second, some consumers cannot perceive an empty site as better than their current site (Section~\ref{si:landscape}).

\subsection{Sweeps}\label{si:sweeps}

A sweep is one simulation experiment, in which we simulate a grid of parameter combinations. Each parameter combination is a cell. We simulate every cell on the same seeds, i.e., the replicate foodwebs of Section~\ref{si:pars}, each with its own assembled origin. Most sweeps are planes, i.e., grids of $21 \times 21$ combinations of two parameters, on 20 seeds. The transects, i.e., the sweeps along one parameter (the share of random dispersal or the lure), use 100 seeds. We call the bridge temperature \Tmid the depth of the sink, so that a warmer bridge is a deeper sink. The two warmest bridge temperatures of the planes that vary \Tmid are 23.8 and \SI{24.5}{\celsius}. Transects and planes at a single bridge temperature use $\Tmid = \SI{24}{\celsius}$. Table~\ref{tab:sweeps} lists the parameter sweeps used to generate the figures.

Since the variation among seeds is larger than the variation along most parameter axes, every comparison is paired within a seed, relative to a reference cell of the same sweep: the cell of the same scenario, adaptation rate, and depth with the swept parameter at its reference value. The reference is $\alpha_2 = 0$, $\xi = 0$, $k_2 = 1$ or $\kappa_W = 0$ on the axis of each of these parameters, and $(\xi, \alpha_2) = (0, 0)$ on the plane of Fig.~\ref{fig:Figure_5}a,b. In the hunger scenario without lure, random dispersal, or adaptation, the rescued fraction falls with depth, from $0.11$ at \SI{23.8}{\celsius} (Fig.~\ref{fig:Figure_2}b) to $0.08$ at \SI{24}{\celsius} (Fig.~\ref{fig:Figure_4}a, 100 seeds) and $0.06$ at \SI{24.5}{\celsius} (Fig.~\ref{fig:Figure_4}c). On the 20 seeds of Fig.~\ref{fig:S2}, it is $0.09$ at \SI{24}{\celsius}. At the baseline, i.e., a bridge as cold as the destination (\SI{10}{\celsius}), it is $0.67$ (Fig.~\ref{fig:Figure_2}a), and $0.70$ with random dispersal at $\xi = 10^{-3}$ (Fig.~\ref{fig:Figure_4}d). At \SI{24.5}{\celsius}, fast adaptation ($\kappa_W = 50$) without random dispersal raises it from $0.06$ to $0.09$ (Fig.~\ref{fig:Figure_4}c).

\begin{table}[!htb]\caption{\textbf{Sweeps used to generate the figures.} Unless stated, $\gamma_0 = 1$, $\ell_0 = 0$, $\alpha_2 = 0$, $D_0 = 10^{-7}$, $k_2 = 1$, $\kappa_W = 0$ and 20 seeds.}
\label{tab:sweeps}
\centering
\footnotesize\linespread{1}\selectfont
\begin{tabular}{@{}L{0.15\textwidth}L{0.36\textwidth}L{0.22\textwidth}L{0.2\textwidth}@{}}\toprule
Figure & Axes & Fixed & Panels \\\midrule
\ref{fig:Figure_1}e--f, \ref{fig:Figure_2}a--e, \ref{fig:S_switch}, \ref{fig:S_entry} & $\alpha_2 \in [0, 0.75]$, $\Tmid \in [10, 24.5]$ & $\xi = 0$ & $w_d(3)$ \\
\ref{fig:Figure_2}f--h, \ref{fig:S_D0}b,e,h & $\xi \in \{0\} \cup [10^{-3}, 1]$ (log), $\log_{10} D_0 \in [-8, -6]$ & $\Tmid = 24$, $\alpha_2 = 0$ & $w_d(3)$ \\
\ref{fig:S_D0}a,d,g & $\alpha_2 \in [0, 0.75]$, $\log_{10} D_0 \in [-8, -6]$ & $\Tmid = 24$, $\xi = 0$, $w_d = 1$ & -- \\
\ref{fig:S_D0}c,f,i & $\alpha_2 \in [0, 0.75]$, $u_0 \in \{0.005, 0.01, 0.02, 0.05, 0.1\}$ & $\Tmid = 24$, $\xi = 0$, $w_d = 1$ & -- \\
\ref{fig:S2}a--c & $\gamma_0 \in \{0\} \cup [10^{-3}, 1]$ (log, 20 points), $\alpha_2 \in [0, 0.75]$ & $\Tmid = 24$, $\xi = 0$ & $w_d(3)$ \\
\ref{fig:S2}d & $1 - \gamma_0 \in \{1, 0.3\} \cup [10^{-8}, 10^{-1}]$ (log) and $\gamma_0 = 1$, $c \in \{10^{-16}, 10^{-19}\}$ & $\Tmid = 24$, $\xi = 0$, $\alpha_2 = 0$, $w_d = 1$ & -- \\
\ref{fig:S2}e & $\ell_0 \in [-0.005, 0.005]$ & $\Tmid = 24$, $\gamma_0 = 0$, $\alpha_2 = 0$, $w_d = 1$ & -- \\
\ref{fig:S_k2}a--c & $\log_2 k_2 \in [-2, 2]$, $\Tmid \in [10, 24.5]$ & $\xi = 0$, $w_d = 1$ & -- \\
\ref{fig:Figure_4}a--b, \ref{fig:Figure_5}c, \ref{fig:S_timing}a, \ref{fig:S_Bmeta}, \ref{fig:S_thresholds} & $\xi \in \{0\} \cup [10^{-6}, 10^{-1/4}]$ (log, 25 points including $\xi = 0$) & $\Tmid = 24$, $w_d = 1$, 100 seeds & $\alpha_2 \in \{0, 0.5\} \times \kappa_W(2)$ \\
\ref{fig:S_timing}b,c & $\xi \in \{0\} \cup [10^{-6}, 1]$ (log, four points per decade) & $\Tmid = 24$, $w_d = 1$, 100 seeds & $\kappa_W(2)$ \\
\ref{fig:S_cutoff} & $\xi \in \{0\} \cup [10^{-12}, 1]$ (log, four points per decade), $\log_{10} c \in [-19, -12]$ & $\Tmid = 24$, $w_d = 1$ & -- \\
\ref{fig:Figure_4}c--h & $\kappa_W \in \{0\} \cup [0.05, 50]$ (log, 11 points), $\Tmid \in [10, 24.5]$ & $w_d = 1$ & $(\xi, \alpha_2) \in \{(0,0),$ $(10^{-3},0),$ $(1,0),$ $(0, 0.5)\}$ \\
\ref{fig:S7} & $\xi \in \{0\} \cup [10^{-3}, 1]$ (log), $\Tmid \in [10, 24.5]$ & $w_d = 1$ & $b_D = \pm 1/4$ \\
\ref{fig:Figure_5}a--b & $\xi \in \{0\} \cup [10^{-3}, 1]$ (log), $\alpha_2 \in [0, 0.75]$ & $\Tmid = 24$, $w_d = 1$ & -- \\
\ref{fig:Figure_5}c, \ref{fig:S_Bmeta}, \ref{fig:S_thresholds} & $\alpha_2 \in [0, 0.75]$ (21 points) & $\Tmid = 24$, $w_d = 1$, 100 seeds & $\xi \in \{0, 10^{-3}\} \times \kappa_W(2)$ \\
\bottomrule
\end{tabular}

\end{table}

\subsection{Terms and response variables}\label{si:vars}

The response variables of Table~\ref{tab:terms} are computed from the consumer biomasses $B_{i,k}$ averaged over the last 20\,\% of the dispersal phase, except the two timing variables, which use every saved time. A cell's value is the median over seeds, paired within seed where a ratio is involved, and figures show medians over seeds, with interquartile ranges on one-dimensional axes. The trophic classes of the table use the trophic levels ${\rm TL}(i)$, which are prey-averaged positions (producers at 0, herbivores at 1), computed on the foodweb of the species pool and not recomputed after the warm-up phase. The criterion for established consumers is relative to the biomass of the consumer at the origin, so a consumer that is lost from the origin is not counted as established at any site. Consumers that are lost from the origin and present at the destination are $0.01\,\%$ of the consumers in the two sweeps of the hunger scenario for which we saved the biomass of every consumer (lure against bridge temperature; share of random dispersal against dispersal ability), and $0.14\,\%$ in the sweep of the fear scenario (share of random dispersal against dispersal ability). Counting them would raise the median rescued fraction of a parameter combination by at most $0.02$ in the hunger scenario and $0.04$ in the fear scenario. The cost, i.e., one minus the $B_{\rm src}$ ratio, is the fraction of consumer biomass that the origin loses, whether this biomass dies in the sink or settles at another site. It is a biomass cost to the origin, not a fitness cost to individuals. In general, a stepping stone is a discrete intermediate site that connects two habitats \cite{saura2014stepping}. Table~\ref{tab:terms} gives the condition under which the bridge acts as one.

\begin{table}[!htb]\small\caption{\textbf{Terms and response variables.} Sums run over consumers. The subscript src denotes the origin site, the source of dispersers. Where: the place of definition or first use.}
\label{tab:terms}
\centering\footnotesize\linespread{1}\selectfont
\begin{adjustbox}{max width=\textwidth}
\begin{tabular}{>{\raggedright\arraybackslash}p{0.22\textwidth}>{\raggedright\arraybackslash}p{0.56\textwidth}>{\raggedright\arraybackslash}p{0.14\textwidth}}\toprule
Term & Definition & Where \\\midrule
Bridge & the middle site, $k = 2$, between the origin and the destination & Fig.~\ref{fig:Figure_1}a \\
Depth & the temperature of the bridge, \Tmid & Sec.~\ref{si:sweeps} \\
Sink & the bridge, for a species $i$ that cannot persist there without immigration, $q^{\rm inv}_i < 0$ & Eq.~\eqref{eq:qinv} \\
Trap & a sink that the species perceives as better than the origin, through its cue or the lure, so the species enters it & Sec.~\ref{sec:design} \\
Behavioral barrier & a bridge, sink or not, that the species does not perceive as better than the origin, so the species remains at the origin & Sec.~\ref{sec:design} \\
Stepping stone & a bridge that consumers cross on their way to the destination, and that is not, or is no longer, a sink for them & Sec.~\ref{sec:design} \\
Home & a bridge where arriving species also persist at origin-level biomass & Sec.~\ref{sec:adaptation} \\
Perceived unsuitability, $\lambda_{i,k}$ & how unfavorable species $i$ perceives site $k$ to be through its cue & Eq.~\eqref{eq:lambda} \\
Lure, $\alpha_2$ & additive offset to the perceived quality of the bridge as assessed from a neighboring site, the same for all consumers & Eq.~\eqref{eq:J_disp} \\
Random dispersal & dispersal at a constant rate that does not depend on the cues; its share $\xi$ is the fraction of the maximal dispersal rate at which a consumer leaves regardless of the cues & Eq.~\eqref{eq:J_disp} \\
Departure-informed term & emigration based on the perceived unsuitability of the current site alone, against a reference, with weight $1 - \gamma_0$ & Sec.~\ref{si:uninformed} \\\midrule
Present & $B_{i,k} > 10^{-6}$ & Sec.~\ref{sec:protocol} \\
Established & $B_{i,k} > 0.1\,B_{i,1}$, a tenth of the species' own origin biomass, for a consumer that is still present at the origin & Sec.~\ref{sec:protocol} \\
Spatial rescue & the colonization of the destination by the consumers of the origin & Sec.~\ref{sec:protocol} \\
Rescued fraction & consumers established at the destination, over $n_{\rm warm}$ & Sec.~\ref{sec:protocol} \\
Species lost & consumers alive at $t_c$ that are present at no site at the end & Sec.~\ref{sec:trap} \\
$B_{\rm src}$ ratio & $B_{\rm src} = \sum_i B_{i,1}$ over its value in the reference cell of the same seed & Sec.~\ref{sec:protocol} \\
Cost & one minus the $B_{\rm src}$ ratio & Sec.~\ref{sec:protocol} \\
Price & loss of consumer biomass at the origin per consumer that a mechanism adds at the destination, in one seed & Sec.~\ref{si:price} \\
Highest trophic level established & maximum ${\rm TL}(i)$ over the consumers established at a site & Fig.~\ref{fig:Figure_2}e \\
Species on the bridge & number of consumers present on the bridge & Fig.~\ref{fig:Figure_2}d \\
Loss probability by trophic level & species lost over the consumers alive at $t_c$, in the classes ${\rm TL} < 3$, 3 to 4 and ${\rm TL} \geq 4$, pooled over seeds & Fig.~\ref{fig:Figure_2}g \\
Establishment time, $t_{\rm est}$ & first saved time since $t_c$ at which $B_{i,3} > 0.1\,B_{i,1}$, median over the consumers that establish & Figs.~\ref{fig:Figure_4}e, \ref{fig:S_timing}a \\
$B_{\rm meta}$ ratio & $B_{\rm meta} = \sum_{i,k} B_{i,k}$ over its value in the reference cell of the same seed & Figs.~\ref{fig:Figure_4}h, \ref{fig:S_Bmeta} \\
Destination-to-origin biomass ratio & $B_{\rm dest}/B_{\rm src}$, with $B_{\rm dest} = \sum_i B_{i,3}$ & Fig.~\ref{fig:Figure_4}f \\
$r^{\rm bridge}_{\rm pred}$ & median of $B_{i,2}/B_{i,1}$ over the predators (${\rm TL} \geq 3$) of a seed, zero for an absent predator & Figs.~\ref{fig:Figure_4}g, \ref{fig:S_k2}c \\
$r^{\rm dest}_{\rm pred}$ & the same with $B_{i,3}$ & Fig.~\ref{fig:Figure_2}e \\
Biomass relative to $t_c$ & $B_{i,k}$ at the end over the species' own biomass at $t_c$, median over the consumers present at the site, by trophic class, with seeds pooled & Fig.~\ref{fig:Figure_2}h \\
\bottomrule
\end{tabular}
\end{adjustbox}
\end{table}

\subsection{Numerics and the piecewise-smooth structure of the model}\label{si:numerics}

Initial conditions are $B_{i,k}(0) = 1$ for every species at the origin and for the producers at the other sites, zero otherwise, and $W_{i,k}(0) = T_k$. As in \cite{moisset2026dispersal}, we replace $ W _ {i, k} $ with $Y_{i,k} = B_{i,k} W_{i,k}$, which removes the singularity at zero biomass from the mixing term. Where $\rho$ has to be evaluated, we recover $W_{i,k} = Y_{i,k}/(B_{i,k} + \varepsilon)$, with $\varepsilon = \sqrt{\texttt{floatmin}} \approx 1.5\times10^{-154}$, which leaves every biomass above $10^{-138}$ unchanged in floating point. The optimum of a species absent from a site plays no role. Immigrating biomass carries the optimum of the site it left through $Y$, so the first arrivals at a site have that optimum. The two phases are two integrations. At the end of the warm-up phase, we store the state, remove the extinct species from the system, and set the reference of the departure-informed term (Section~\ref{si:uninformed}). The dispersal phase then starts from that state. We integrate with the Dormand--Prince method (\texttt{DP5}) of \texttt{OrdinaryDiffEq.jl} 6.101.0 (\texttt{OrdinaryDiffEqCore} 1.26.2) in Julia 1.10.9, in the default environment of the cluster, with the package versions of the deposited Manifest. The absolute and relative tolerances are $10^{-9}$ and $10^{-6}$, with at most $10^7$ steps per phase. During the integration, we reject steps that leave the non-negative orthant. Once the biomass of a species summed over sites falls below $10^{-4}$, a discrete callback removes it, i.e., sets its $B_{i,k}$ and $Y_{i,k}$ to zero at every site. Dispersal rates below the cutoff $c = 10^{-16}$ are set to zero (we vary it over $[10^{-19}, 10^{-12}]$ in Fig.~\ref{fig:S_cutoff}). Where a local biomass is below $10^{-12}$ and decreasing, it decreases instead at the per capita rate $10^{-8}$~s$^{-1}$, i.e., $\dot B_{i,k} = -10^{-8} B_{i,k}$, whether the decline would otherwise be faster or slower (the decline floor). The decline floor was introduced in the first version of the code. It smooths the approach of a vanishing biomass to zero for the explicit solver, which otherwise takes small steps there. Removing the decline floor does not change the slow tail of the rescued fraction, which a smaller cutoff reveals below the step (Section~\ref{si:cutoff}). Convergence callbacks are disabled, so every run continues to the end of the phase. We save the state every $2\times10^6$~s. The response variables are averages over the saved states of the last 20\,\% of the dispersal phase, and the establishment time is evaluated on the same time grid.

Biomasses that start non-negative remain non-negative, i.e., the non-negative orthant of the biomasses is invariant. For species $i$ and an ordered pair of adjacent sites $(k,l)$, the informed term is continuous, because $g$ is continuous at $u = 0$, but it is only piecewise smooth. The slope $g'$ jumps from 0 to $1/u_0$ across the switching surface $\lambda_{i,k} - \lambda_{i,l|k} + \alpha_l = 0$ (Section~\ref{sec:structure}). On the side on which the species perceives the neighboring site as worse, which we call the closed side, $g = 0$ and the informed flux is exactly zero. For $(k,l) = (1,2)$, i.e., for dispersal from the origin to the bridge, the switching surface is the set of states at which the lure equals the difference of Eq.~\eqref{eq:dlam}. The entry threshold is the value of this difference at $t_c$. A species is then on the closed side, and does not enter the bridge through the informed term, as long as the lure is below its entry threshold. As \Tmid or $\alpha_2$ varies, the role of the bridge for a species changes when the species crosses this surface. The thermal performance $\rho$ has a kink, i.e., an abrupt change of slope, at the temperature at which it reaches zero, $T = W + \SI{10.2}{K}$. With adaptation ($\kappa_W > 0$), the derivative of $\rho$ with respect to $W_{i,k}$, which drives $\dot W_{i,k}$, jumps at this kink from $2/10.2$~K$^{-1}$ to zero. For producers, the magnitude of $G_{i,k}$ in the fitness gradient (Section~\ref{si:rho}) adds a kink at $G_{i,k} = 0$. The taper $s_{i,k,\epsilon}$ is continuous and never active, since every optimum stays between the destination and the warmest bridge temperatures, 283 and 297.5~K. The numerical implementation adds two discontinuities: the cutoff $c$ on the dispersal rates and the decline floor. The discrete events are the connection of the sites at $t_c$ and the irreversible removal of each extinct species. At most $n_S$ such removals occur per phase. We do not perform a stability analysis, apart from the invasion growth rate of a consumer on the empty bridge, i.e., the sink criterion.

Extinctions are threshold events, so round-off could in principle change which species go extinct. We therefore re-ran the dispersal phase of four cells at $\Tmid = \SI{23.8}{\celsius}$ for all 20 seeds, from the same assembled state: i) the reference cell of the hunger scenario, ii) the fear scenario at $D_0 = 10^{-6}$, iii) the hunger scenario at $\alpha_2 = 0.5$, and iv) the hunger scenario at $\xi = 10^{-3}$ with $\kappa_W = 2.3$. In the variant runs, we perturbed every biomass by a relative factor $1 + 10^{-12}\eta$ (five variants) or $1 + 10^{-9}\eta$ (one), with $\eta$ standard normal, tightened the tolerances to $10^{-12}$ and $10^{-9}$, or switched the dense linear algebra from MKL to OpenBLAS. In none of the 418 pairs, i.e., a variant run and a baseline run of the same cell and seed on the same node, did the set of extinct species or the rescued fraction change. The same holds for 22 further pairs of cell ii with the fear term of Eq.~\eqref{eq:Qtilde}, instead of the earlier version of Section~\ref{si:landscape}. The consumer biomass at the origin changed by $10^{-8}$ (median) to $6\times10^{-5}$ (maximum), relative to a between-seed interquartile range of order one. The warm-up phase gives bit-identical results on the seven cluster nodes. The assembled foodwebs at $\kappa_W$ from $0.05$ to $23$ match those at $\kappa_W = 0$, and at $\kappa_W = 50$ they differ by $2\times10^{-6}$ in biomass and do not differ in species composition. Comparisons across $\kappa_W$ therefore pair identical assembled foodwebs.

\FloatBarrier
\section{The departure-informed term and the bias of the reference}\label{si:uninformed}

Consumers may also emigrate using information from their current site only, i.e., departure-informed (exit-only) dispersal \cite{clobert2009informed}. The general propensity is
\begin{equation}
    J_{i,kl} = \left(1 - \xi\right)\left[\gamma_0\, g\!\left(\lambda_{i,k} - \lambda_{i,l|k} + \alpha_l\right) + \left(1-\gamma_0\right) g\!\left(\lambda_{i,k} - \lambda_{i}^{\rm ref}\right)\frac{1}{n_k}\right] + \xi,
    \qquad \lambda_i^{\rm ref} = \lambda_{i,s}(t_c) + \ell_0,\label{eq:G_general}
\end{equation}
where $\gamma_0 \in [0, 1]$ is the weight of the informed term of Eq.~\eqref{eq:J_disp} and $n_k$ the number of neighbors of site $k$. The departure-informed term compares consumer $i$'s perceived unsuitability at its current site with a reference $\lambda_i^{\rm ref}$, i.e., its expectation about unobserved sites. The reference is its own perceived unsuitability at the origin ($s = 1$) at $t_c$, plus a bias $\ell_0$ uniform across consumers. With $\ell_0 > 0$, a consumer stays until the perceived unsuitability of its site has increased by $\ell_0$. With $\ell_0 \ll -u_0$, the term becomes cue-independent, i.e., random dispersal. The main text uses $\gamma_0 = 1$.

\begin{figure}[!htb]
    \centering
    \includegraphics[width=0.9\textwidth]{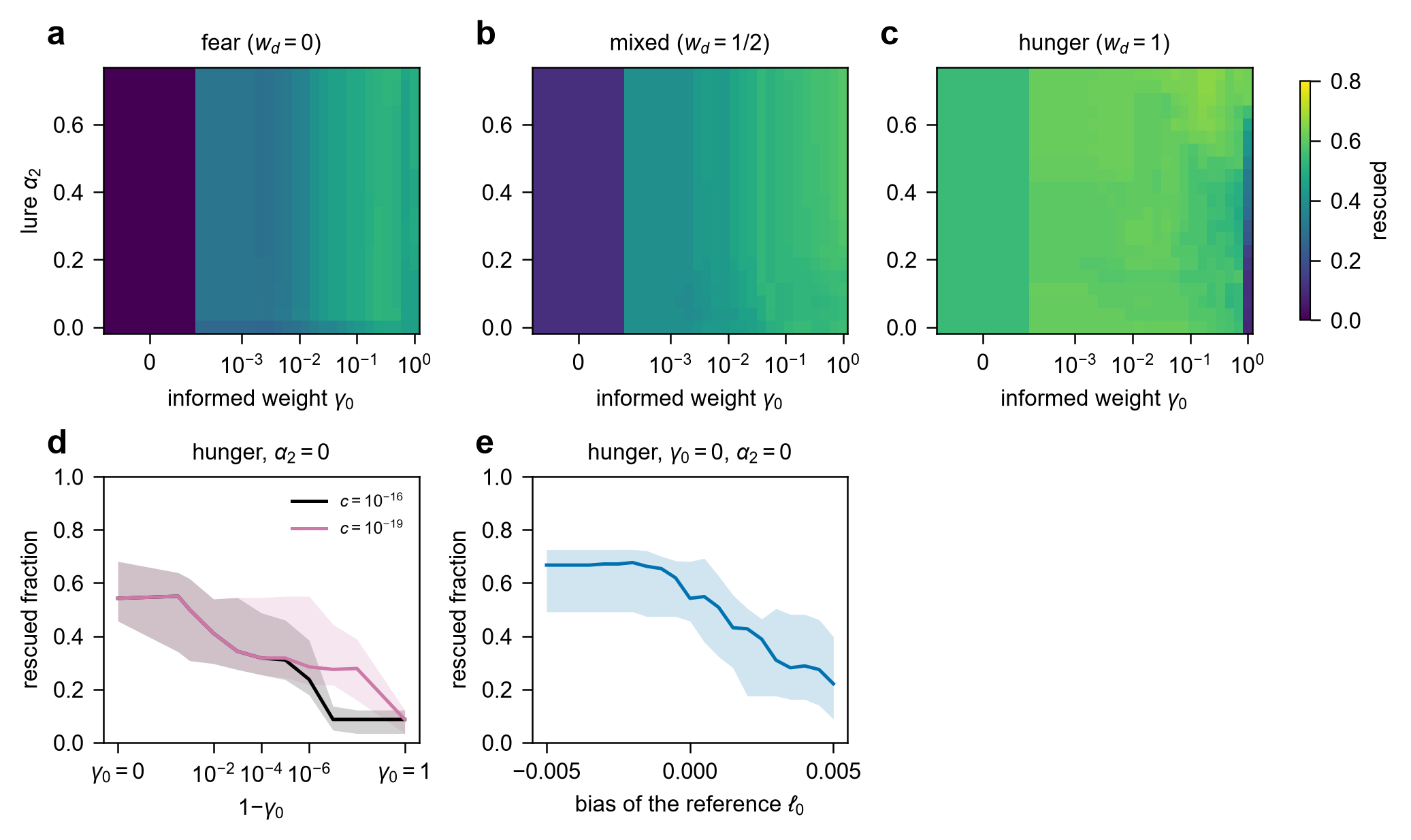}
    \caption{\textbf{The departure-informed term allows consumers to enter the bridge in the hunger scenario and not in the fear scenario.} $\Tmid = \SI{24}{\celsius}$, $\xi = 0$, $D_0 = 10^{-7}$ and $\kappa_W = 0$. \textbf{a--c.} Rescued fraction on the ($\gamma_0$, lure) plane at $\ell_0 = 0$ for the three scenarios, with $\gamma_0 = 0$ on the left of the logarithmic axis. The color scale runs from 0 to 0.8. In the fear and mixed scenarios, the rescued fraction grows with the informed weight. In the hunger scenario, it drops at $\gamma_0 = 1$ without a lure. \textbf{d.} Hunger scenario at $\alpha_2 = 0$ along $1 - \gamma_0$ for two cutoffs, $c = 10^{-16}$ and $10^{-19}$. The axis runs from $\gamma_0 = 0$ on the left to $\gamma_0 = 1$ on the right, with ticks at $1 - \gamma_0 = 10^{-2}$, $10^{-4}$ and $10^{-6}$. \textbf{e.} Hunger scenario at $\gamma_0 = 0$ and $\alpha_2 = 0$ along the bias $\ell_0$. Medians over 20 seeds, with interquartile ranges in d and e.} \label{fig:S2}
\end{figure}

After $t_c$, the assembled foodweb at the origin keeps changing, and the perceived unsuitability of the origin to a consumer deviates from the reference of this consumer by $10^{-3}$ to $10^{-2}$. A consumer that then perceives the origin as worse than its reference leaves, whatever the perceived quality of the bridge, and can cross a sink without a lure (Fig.~\ref{fig:S2}). In the hunger scenario without a lure, the rescued fraction is 0.54 at $\gamma_0 = 0$ and 0.55 to 0.6 for $0 < \gamma_0 \le 0.7$, but only 0.09 at $\gamma_0 = 1$ (Fig.~\ref{fig:S2}c). It declines from 0.55 at $\gamma_0 = 0.7$ to 0.32 at $1 - \gamma_0 = 10^{-4}$. It then drops to its $\gamma_0 = 1$ value, where the departure-informed flux falls below the cutoff, between $1 - \gamma_0 = 10^{-6}$ and $10^{-7}$ for $c = 10^{-16}$ and below $10^{-8}$ for $c = 10^{-19}$ (Fig.~\ref{fig:S2}d). In the fear and mixed scenarios, the rescued fraction is close to zero at $\gamma_0 = 0$ and jumps at the first increment of $\gamma_0$, through the informed fear term (Fig.~\ref{fig:S2}a,b). For the departure-informed term, the bias of the reference acts as the lure. At $\gamma_0 = 0$ in the hunger scenario, a bias toward the origin, $\ell_0 = +0.005$, lowers the rescued fraction from 0.54 to 0.22, a decrease in 17 of 20 seeds. At $\ell_0 = -0.005$, the rescued fraction rises to 0.67 (Fig.~\ref{fig:S2}e).

\FloatBarrier
\section{Sensitivity analyses and controls}\label{si:planes}

\subsection{The entry threshold compared with the simulations}\label{si:entry}

\begin{figure}[!htb]
    \centering
    \includegraphics[width=\textwidth]{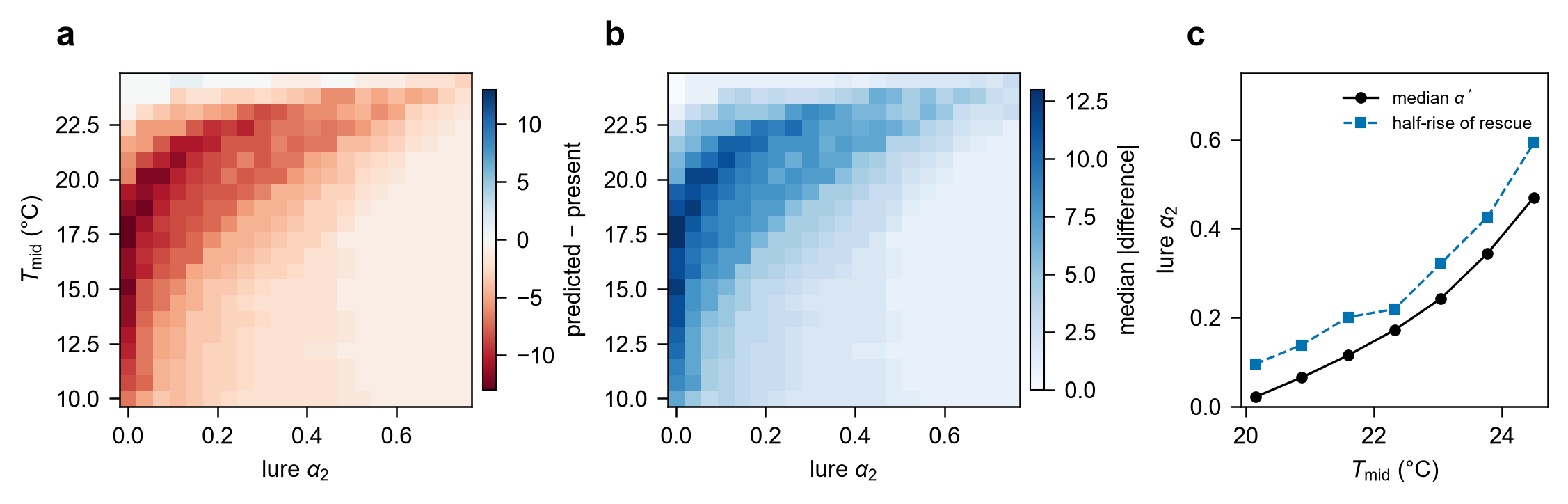}
    \caption{\textbf{The entry predicted at $t_c$ compared with the occupancy of the bridge in the simulations.} Hunger scenario, $\xi = 0$, $\kappa_W = 0$, on the (lure, depth) plane of Fig.~\ref{fig:Figure_2}a, 20 seeds. \textbf{a.} Number of consumers with $\alpha^\star_i < \alpha_2$ at $t_c$ minus the number present on the bridge at the end, median over seeds. The color scale is symmetric about zero and reaches the largest difference. \textbf{b.} Median absolute difference. \textbf{c.} Median entry threshold $\alpha^\star$ (the white curve of Fig.~\ref{fig:Figure_2}a) and the lure at which the rescued fraction completes half of its rise along each row, against the depth.} \label{fig:S_entry}
\end{figure}

On the plane of Fig.~\ref{fig:Figure_2}a, we compare the number of consumers with $\alpha^\star_i < \alpha_2$ at $t_c$ (Eq.~\eqref{eq:dlam}) with the number present on the bridge at the end (Fig.~\ref{fig:S_entry}a,b). The median absolute difference is four consumers above \SI{20}{\celsius} and three below (Fig.~\ref{fig:S_entry}b). The bridge holds more consumers than predicted, mostly consumers that enter after their prey has changed the perceived quality of the bridge (Fig.~\ref{fig:S_entry}a). The rescued fraction rises at larger lures than those at which consumers enter the bridge (Section~\ref{sec:trap}). At each bridge temperature above about \SI{20}{\celsius}, when the lure equals the median entry threshold, $\alpha^\star$ (the white curve of Fig.~\ref{fig:Figure_2}a), the rescued fraction has completed only 22 to 46\,\% of its increase with the lure. The rescued fraction completes half of this increase at a lure $\alpha_2$ that is 0.05 to 0.12 larger than the median entry threshold (Fig.~\ref{fig:S_entry}c).

\subsection{Dispersal ability}\label{si:D0}

\begin{figure}[!htb]
    \centering
    \includegraphics[width=0.9\textwidth]{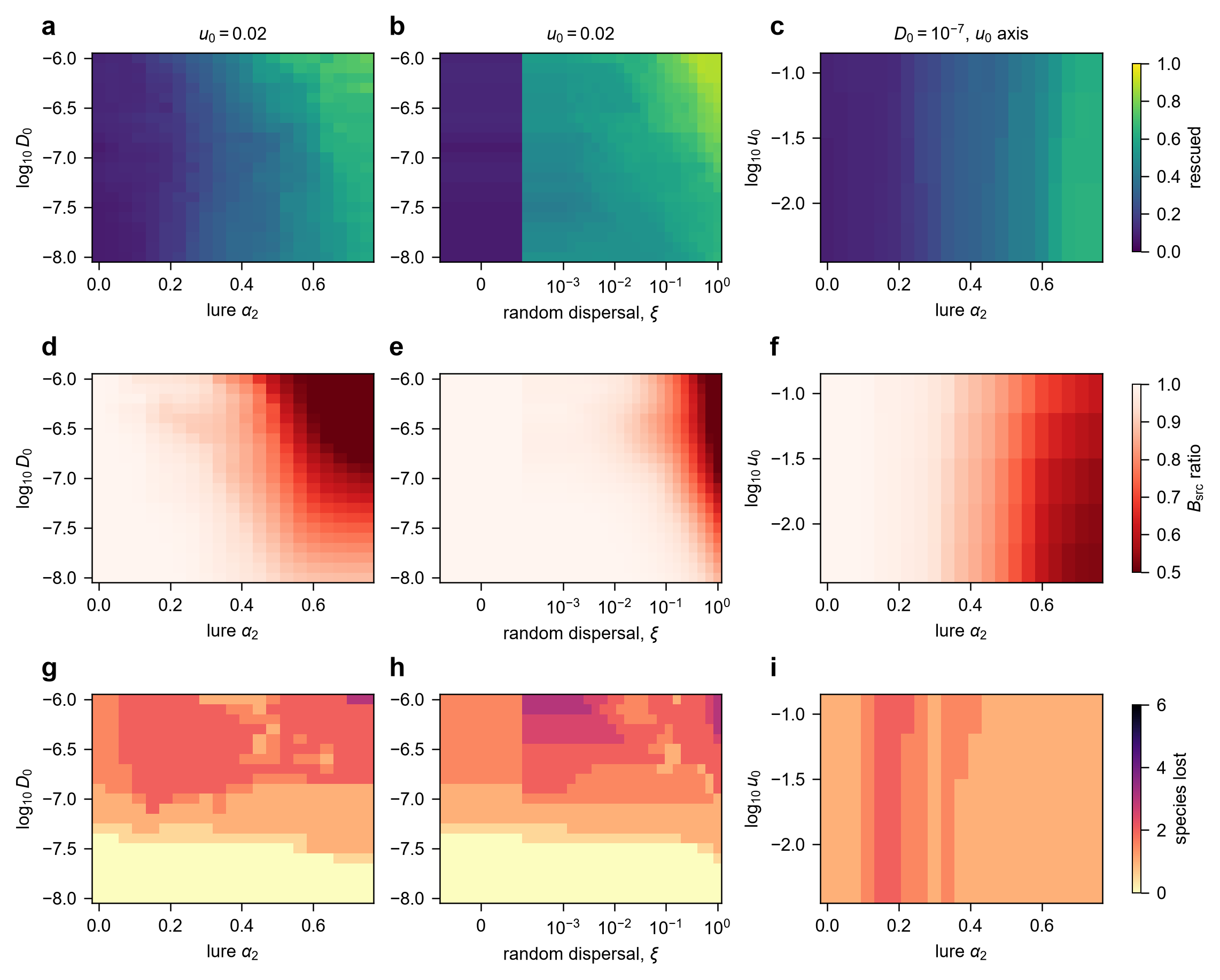}
    \caption{\textbf{The dispersal ability and the half-saturation change the costs, whereas the rescued fraction rises at nearly the same lure.} Hunger scenario, $\Tmid = \SI{24}{\celsius}$, $\kappa_W = 0$. The entry threshold, which is computed at $t_c$ and depends on neither parameter (Section~\ref{si:landscape}), is not drawn. Columns: the (lure, $\log_{10} D_0$) plane at $\xi = 0$ (a, d, g), the ($\xi$, $\log_{10} D_0$) plane at $\alpha_2 = 0$ (b, e, h), and the (lure, $\log_{10} u_0$) plane at $\xi = 0$ and $D_0 = 10^{-7}$ (c, f, i). $u_0 = 0.02$ in the first two columns. \textbf{a--c.} Rescued fraction, with the color scale from 0 to 1. \textbf{d--f.} $B_{\rm src}$ ratio relative to $\alpha_2 = 0$ (d, f) or $\xi = 0$ (e) at the same $D_0$ or $u_0$ and seed, with the color scale from 0.5 to 1.0, which saturates at the upper right of d and e. \textbf{g--i.} Species lost per seed. Medians over 20 seeds.} \label{fig:S_D0}
\end{figure}

For the lure, the entry threshold does not depend on $D_0$ (Section~\ref{si:landscape}), whereas the cost of the lure grows with the dispersal ability (rescued fraction in Fig.~\ref{fig:S_D0}a, cost in Fig.~\ref{fig:S_D0}d). The rescued fraction rises at the first increment of $\xi$ at every $D_0$, and $\xi = 10^{-3}$ leaves the biomass at the origin close to its reference (Fig.~\ref{fig:S_D0}b,e). In the median over seeds, a first consumer is lost from $D_0 \approx 6\times10^{-8}$ on, and one consumer is lost at the default $10^{-7}$ (Fig.~\ref{fig:S_D0}h). Section~\ref{si:landscape} gives the effect of $u_0$ (Fig.~\ref{fig:S_D0}c,f). In the fear scenario at $D_0 = 10^{-6}$ (Fig.~\ref{fig:Figure_2}f--h), the top predators (trophic level 4 or higher) decline at the origin, where half of them disappear: of the 332 top predators alive at $t_c$ in the 20 seeds, 51\,\% are absent from the origin at the end of the dispersal phase.

\subsection{The allometric exponent of dispersal}

\begin{figure}[!htb]
    \centering\includegraphics[width=0.6\textwidth]{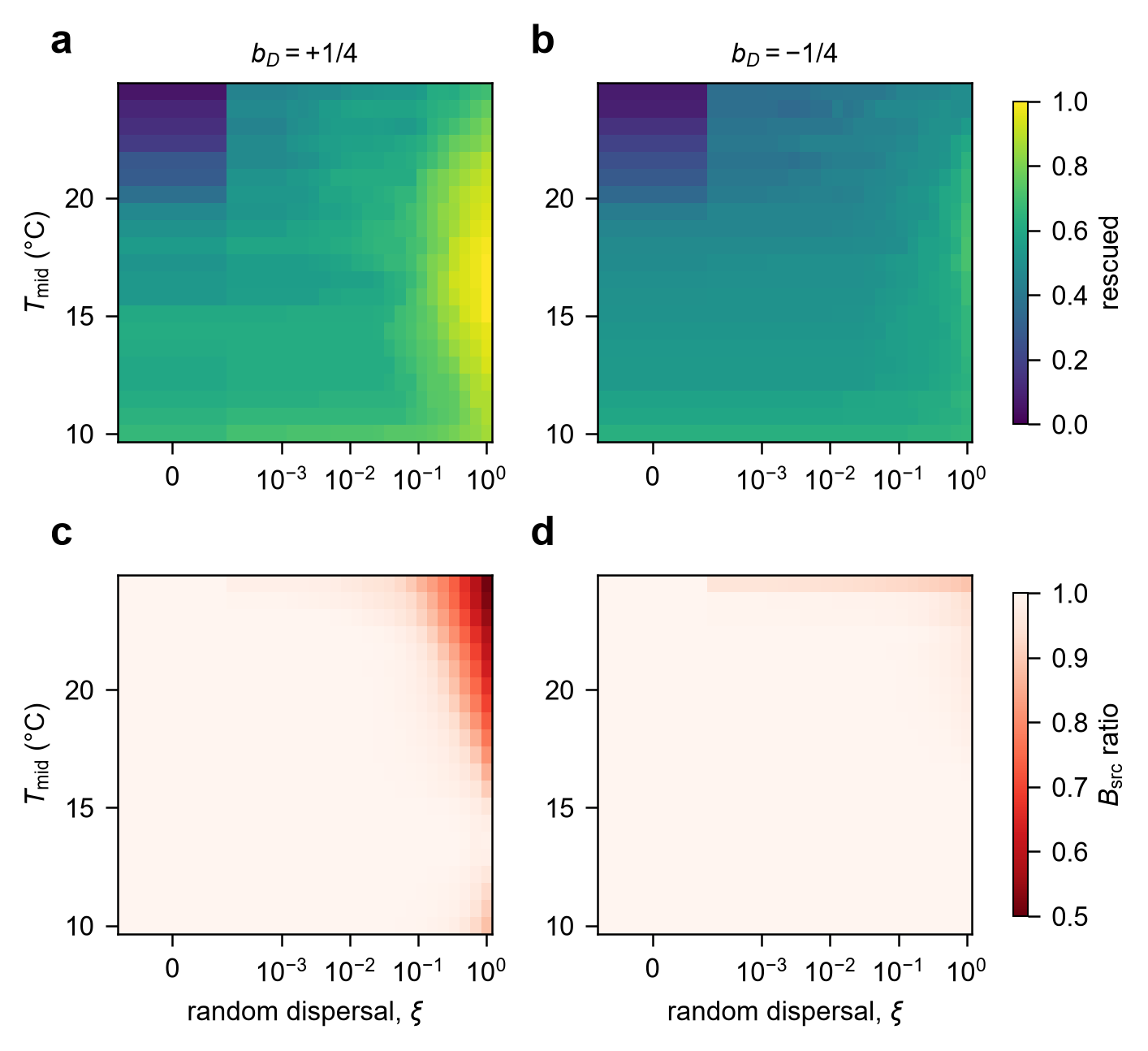}
    \caption{\textbf{Reversing the sign of the allometric exponent of dispersal mainly reduces the spatial rescue by a large share of random dispersal.} Hunger scenario, $\alpha_2 = 0$, $D_0 = 10^{-7}$ and $\kappa_W = 0$, on the $(\xi,\Tmid)$ plane, with $b_D = +1/4$, the model of the main text (\textbf{a, c}), and $b_D = -1/4$ (\textbf{b, d}). Rescued fraction (a, b, color scale from 0 to 1) and $B_{\rm src}$ ratio relative to $\xi = 0$ in the same seed (c, d). With $b_D = -1/4$, the $B_{\rm src}$ ratio stays close to 1, with a loss of 5 to 11\,\% at the warmest bridge (d). Medians over 20 seeds.} \label{fig:S7}
\end{figure}

With an allometric exponent of dispersal of the opposite sign, $b_D = -1/4$, the maximal dispersal rate decreases with body mass, and emigration relative to metabolic turnover scales as $M_i^{0.06}$ (instead of the $M_i^{0.56}$ of Section~\ref{si:pars}, with $b_D = 1/4$). The step at the first increment of $\xi$ remains for warm bridges (Fig.~\ref{fig:S7}b). At $\xi = 10^{-3}$, the origin loses about 5\,\% of its consumer biomass at the warmest bridge and less at the other bridge temperatures (Fig.~\ref{fig:S7}d). The spatial rescue by a large share of random dispersal is weaker, with a rescued fraction of 0.49 instead of 0.76 at \SI{23.8}{\celsius} and $\xi = 1$ (Fig.~\ref{fig:S7}a,b).

\subsection{Timing and the length of the dispersal phase}\label{si:timing}

\begin{figure}[!htb]
    \centering
    \includegraphics[width=\textwidth]{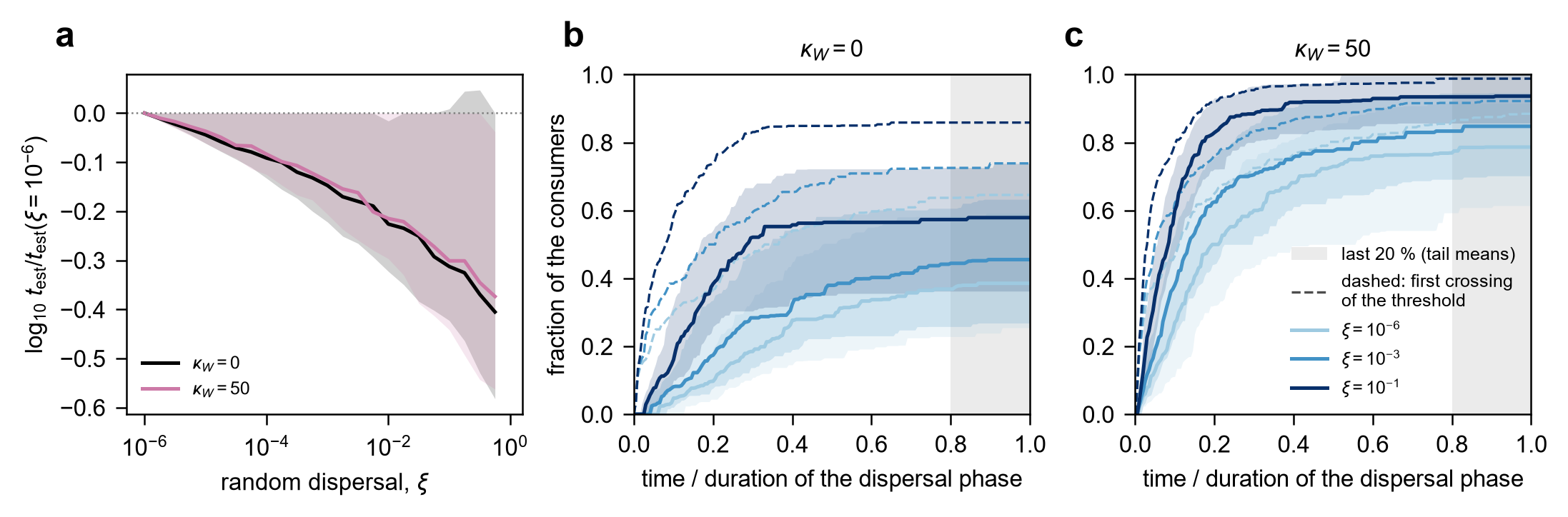}
    \caption{\textbf{The establishment time changes little with the share of random dispersal, and the rescued consumers establish within the dispersal phase.} Hunger scenario at $\Tmid = \SI{24}{\celsius}$, $\alpha_2 = 0$, $D_0 = 10^{-7}$, 100 seeds. \textbf{a.} Establishment time at the destination from $\xi = 10^{-6}$ on, relative to its value at $\xi = 10^{-6}$ in the same seed, in orders of magnitude, without ($\kappa_W = 0$) and with fast ($\kappa_W = 50$) adaptation. \textbf{b, c.} Solid lines: fraction of the consumers alive at $t_c$ that are established at the end and have started their final uninterrupted period of establishment by time $t$. Dashed lines: fraction that have crossed the establishment threshold at least once by $t$. Light to dark blue: $\xi = 10^{-6}$, $10^{-3}$ and $10^{-1}$. Time is in units of the duration of the dispersal phase. Gray zone: the last 20\,\% of the dispersal phase, over which the response variables are averaged. Without adaptation (b) and with fast adaptation (c). Medians and interquartile ranges over seeds.} \label{fig:S_timing}
\end{figure}

Above the step of Fig.~\ref{fig:Figure_4}a, the dispersal flux determines how many consumers establish at the destination. Their establishment time decreases by only $0.4$ orders of magnitude (a factor of about 2.5) while $\xi$ increases by almost six orders of magnitude (Fig.~\ref{fig:S_timing}a). At $\xi = 10^{-3}$, thermal adaptation shortens the establishment time at the destination by at most about 0.25 orders of magnitude (a factor of less than 2), with the largest effect at the warmest bridges (Fig.~\ref{fig:Figure_4}e).

The fraction of consumers that have crossed the establishment threshold at least once reaches a plateau within the dispersal phase for every $\xi$ shown (dashed, Fig.~\ref{fig:S_timing}b,c). Over the last 20\,\% of the phase, the fraction established changes by less than 0.02 at every $\xi$, with or without adaptation. A longer dispersal phase would therefore not change the rescued fractions we report at these values of $\xi$ ($10^{-6}$ to $10^{-1}$). The last consumers to establish are mostly top predators, which establish after their prey.

\subsection{Establishment and presence thresholds}

\begin{figure}[!htb]
    \centering
    \includegraphics[width=0.75\textwidth]{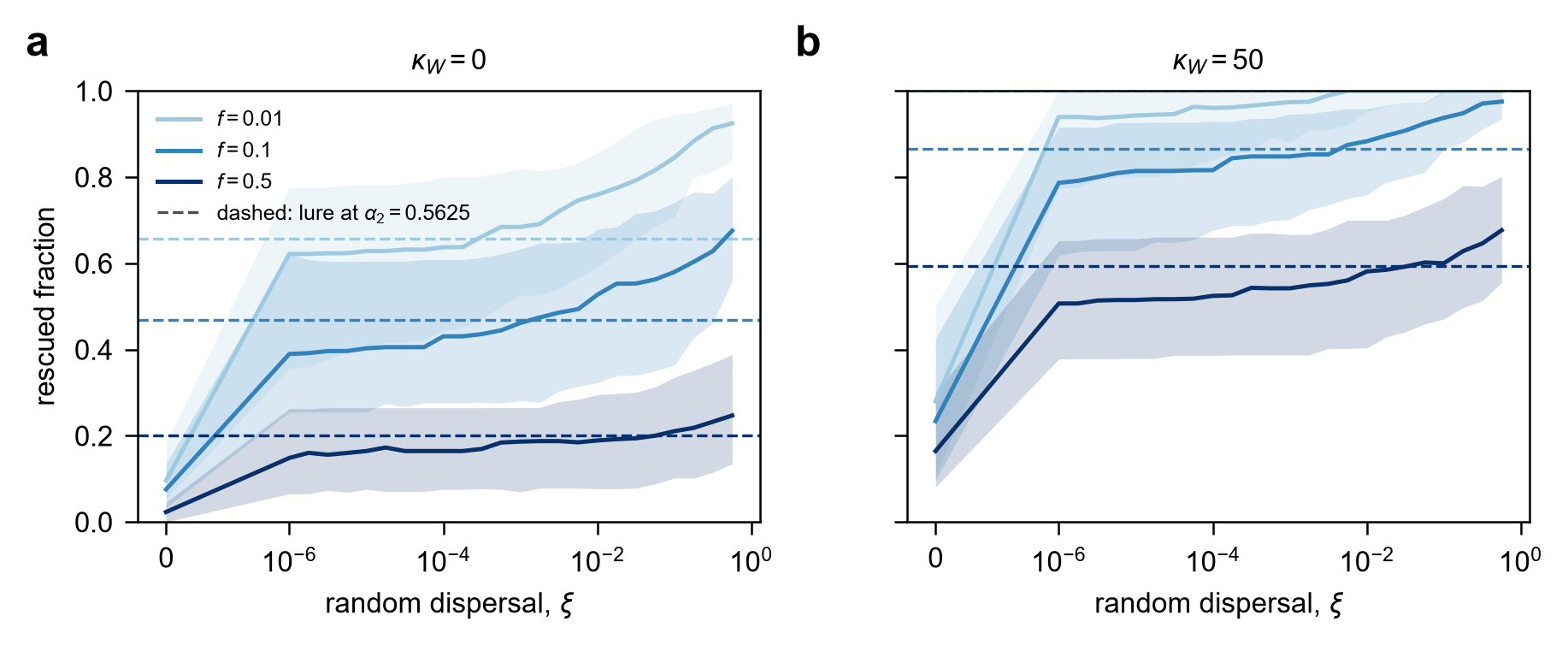}
    \caption{\textbf{The step and the matched rescue of the lure and random dispersal hold under the three establishment criteria that we checked.} Rescued fraction against the share of random dispersal (hunger scenario, $\Tmid = \SI{24}{\celsius}$, $\alpha_2 = 0$, $D_0 = 10^{-7}$, 100 seeds). A consumer counts as established at the destination if its biomass there exceeds a fraction $f$ of its biomass at the origin, $f \in \{0.01, 0.1, 0.5\}$ ($f = 0.1$ in every other figure). Dashed lines: the rescued fraction of the lure at $\alpha_2 = 0.5625$ ($\xi = 0$) with the same $f$. \textbf{a.} Without adaptation. \textbf{b.} With fast adaptation ($\kappa_W = 50$). Medians and interquartile ranges over seeds.} \label{fig:S_thresholds}
\end{figure}

The establishment criterion changes the level of the rescued fraction, but the step and the matched rescue of the lure and random dispersal hold for every criterion we checked (Fig.~\ref{fig:S_thresholds}). With an establishment factor of 0.01 or 0.5 instead of 0.1, the rescued fraction at $\xi = 10^{-6}$ is 0.62 or 0.15 instead of 0.39. In both cases, random dispersal at $\xi = 10^{-3}$ matches the rescued fraction of the lure at $\alpha_2 = 0.5625$ (0.68 compared with 0.66, and 0.19 compared with 0.20). Raising the presence threshold from $10^{-6}$ to $10^{-4}$ changes no value by more than 0.023.

\subsection{The dispersal cutoff}\label{si:cutoff}

\begin{figure}[!htb]
    \centering
    \includegraphics[width=0.8\textwidth]{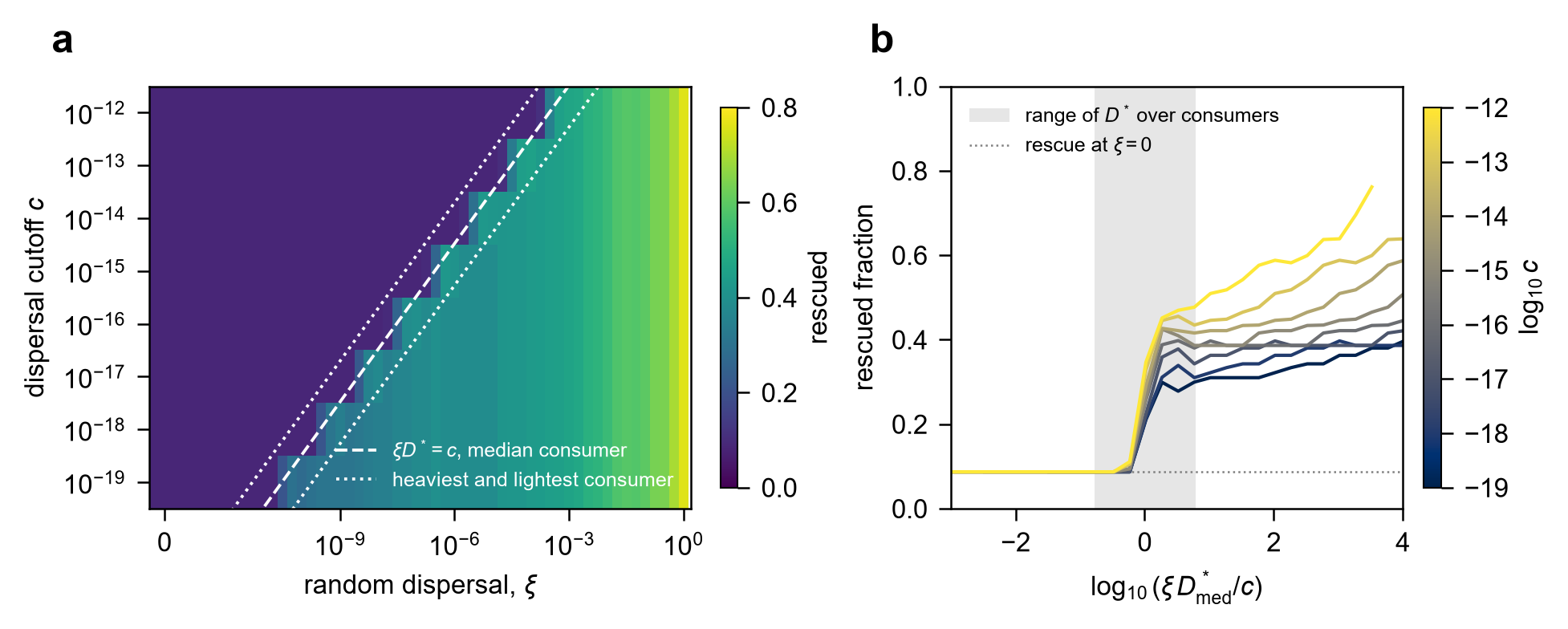}
    \caption{\textbf{The step along the share of random dispersal occurs at the dispersal cutoff.} Hunger scenario at $\Tmid = \SI{24}{\celsius}$, $\alpha_2 = 0$, $\kappa_W = 0$, $D_0 = 10^{-7}$, 20 seeds. \textbf{a.} Median rescued fraction on the plane of the share of random dispersal, $\xi$, and the cutoff $c$ below which dispersal rates are set to zero ($10^{-16}$ in every other figure, except for Fig.~\ref{fig:S2}d, which also uses $10^{-19}$). The color scale runs from 0 to 0.8. White lines: $\xi D^\star = c$, where the random dispersal rate of a consumer reaches the cutoff, for the median consumer (dashed, $D^\star = D^\star_{\rm med}$) and for the heaviest and the lightest consumer (dotted). Here $D^\star = D^\star_i/d$ is the maximal rate toward one neighbor, and $D^\star_{\rm med}$ is its median over the consumers alive at $t_c$. \textbf{b.} The rows of a, colored by $\log_{10} c$, against $\xi D^\star_{\rm med}/c$. Every curve rises at zero on the logarithmic horizontal axis, i.e., where the random dispersal rate of the median consumer equals the cutoff, within the range of $D^\star$ over the consumers (gray band). Dotted line: the rescued fraction at $\xi = 0$.} \label{fig:S_cutoff}
\end{figure}

Varying the cutoff $c$ over seven orders of magnitude shifts the step of Fig.~\ref{fig:Figure_4}a by the same factor (Section~\ref{sec:passive}). The rescued fraction rises at the value of $\xi$ at which the random dispersal rate of the median consumer reaches $c$, and above this value it is the same for every $c$ (Fig.~\ref{fig:S_cutoff}). For $\xi$ to the left of the dotted line of the heaviest consumer (Fig.~\ref{fig:S_cutoff}a), the cutoff sets to zero the dispersal rate of every consumer that leaves a site only through random dispersal. The response therefore equals that at $\xi = 0$. At the lowest cutoff, $c = 10^{-19}$, the slow tail of the rescued fraction, i.e., its slow decrease toward smaller $\xi$, reaches 0.28 at $\xi = 10^{-10}$ (Fig.~\ref{fig:S_cutoff}a, 20 seeds). Along this tail, the rescued fraction decreases by about 0.03 for each tenfold decrease of $\xi$ below $10^{-6}$. Without the decline floor, at absolute tolerances of $10^{-9}$ and $10^{-20}$, the tail agrees to the third decimal. Section~\ref{si:propagules} gives the time scale that explains this tail.

\subsection{Random crossing in individuals}\label{si:propagules}

Consider a consumer $i$ for which the bridge is a sink, $q^{\rm inv}_i < 0$, and which enters it only through random dispersal. With $\delta_i = D^\star_i/d_{kl}$, its biomass on the bridge relaxes to $B^\ast_{i,2}$, and the share of the origin population that reaches the destination per unit time is $p_i$,
\[
    B^\ast_{i,2} = \frac{\xi\,\delta_i\,B_{i,1}}{|q^{\rm inv}_i| + \delta_i\left(J_{i,21} + J_{i,23}\right)}, \qquad
    p_i = \frac{\delta_i J_{i,23}\,B^\ast_{i,2}}{B_{i,1}} \approx \frac{\xi\,\delta_i^2}{|q^{\rm inv}_i| + 2\delta_i}.
\]
The approximation holds under hunger-driven dispersal, since a consumer with producer prey perceives the hot bridge as worse than both neighboring sites, so $J_{i,21}$ and $J_{i,23}$ are close to one. A consumer without producer prey perceives the destination as better than the bridge only once its prey have established there. Until then, it leaves the bridge toward the destination through random dispersal alone, so the populations given below are lower bounds for such consumers. As a fraction of the origin population, $p_i$ does not depend on the area of the sites. For $M_i = 1$~g at $\Tmid = \SI{24}{\celsius}$ and the default $D_0$, $\delta_i$ is $10^{-2}$ and $|q^{\rm inv}_i| \le x_{i,2} \approx 0.95$ per demographic time. For this consumer, $\xi = 10^{-3}$ corresponds to one emigrant per year from $3\times10^4$ individuals. Of these random emigrants, a share $p_i/(\xi\delta_i)$ crosses: about one in a hundred through a deep sink, $|q^{\rm inv}_i| \approx x_{i,2}$, and one in two through a shallow one, $|q^{\rm inv}_i| \to 0$. Here, deep and shallow refer to the magnitude of the negative invasion growth rate at this bridge temperature, whereas the depth of Section~\ref{si:sweeps} is the bridge temperature. At $\xi = 10^{-3}$, $p_i$ lies between $10^{-7}$ (deep sink) and $5\times10^{-6}$ (shallow sink) per demographic time. One individual is then expected to cross within fifty demographic times, i.e., half of the dispersal phase, if the origin holds more than about $10^{4}$ (shallow sink) to $2\times10^{5}$ (deep sink) individuals. The shallow-sink value includes the time that the biomass on the bridge needs to approach its stationary value, i.e., $1/(|q^{\rm inv}_i| + 2\delta_i)$, up to 50 demographic times. For the consumers rescued at $\xi = 10^{-3}$, whose median body mass is 157~g, the median origin population needed is 1400 individuals (interquartile range 950 to 2200). It is 1800 (1300 to 2600) for the consumers for which the bridge is a sink and 990 (740 to 1300) for those for which it is not a sink. At $\xi = 10^{-6}$, the origin populations needed are a thousand times larger.

At the destination, a consumer with producer prey and per capita growth rate $Q_{i,3} > 0$ (Eq.~\eqref{eq:Q}) grows from this inflow as $B_{i,3}(t) \approx p_i B_{i,1}(e^{Q_{i,3} t} - 1)/Q_{i,3}$. It is established, $B_{i,3} = 0.1\,B_{i,1}$, after
\[
    t_{{\rm est},i} \approx \frac{1}{Q_{i,3}}\ln\!\left(1 + \frac{0.1\,Q_{i,3}}{p_i}\right),
\]
which grows with $\ln(1/\xi)$, consistent with the small change of the establishment time along $\xi$ (Fig.~\ref{fig:S_timing}a) and with the slight decrease of the rescued fraction below the step (Fig.~\ref{fig:S_cutoff}). These estimates treat biomass as continuous. With whole individuals, crossing by a small share of random dispersal is a sequence of rare events, and spatial rescue becomes a probability for each consumer. A consumer crosses only if at least one of its individuals crosses the sink within the dispersal phase, which favors abundant consumers. The lure moves a large share of each population, so demographic stochasticity should affect it less, and the cost gap between the lure and random dispersal should narrow in small populations.

\section{The resource capacity of the bridge}\label{si:k2}

\begin{figure}[!htb]
    \centering
    \includegraphics[width=\textwidth]{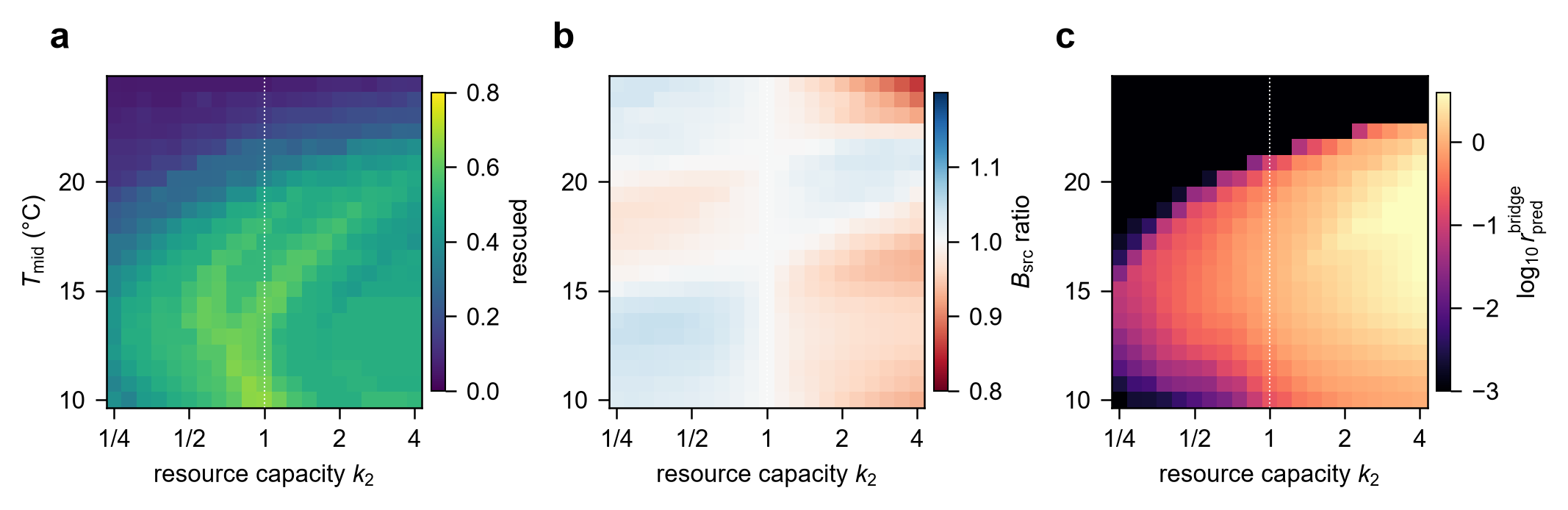}
    \caption{\textbf{Under hunger-driven dispersal, the rescued fraction peaks at $k_2 = 1$ for cold bridges.} Hunger scenario ($w_d = 1$), informed dispersal only ($\xi = 0$), no adaptation ($\kappa_W = 0$), $D_0 = 10^{-7}$, against the resource capacity of the bridge, $k_2$, and the depth \Tmid. The dotted line marks $k_2 = 1$. \textbf{a.} Rescued fraction, with the color scale from 0 to 0.8. \textbf{b.} $B_{\rm src}$ ratio relative to $k_2 = 1$, with the color scale from 0.8 to 1.2. \textbf{c.} Predators' biomass on the bridge relative to the origin, $r^{\rm bridge}_{\rm pred}$, on a logarithmic scale. Black is the lower limit of the color scale, $\log_{10} r^{\rm bridge}_{\rm pred} = -3$, i.e., no predator on the bridge. Medians over 20 seeds, paired within seed.} \label{fig:S_k2}
\end{figure}

The lure makes consumers perceive the bridge as richer than it is, whereas the resource capacity $k_2 \in [1/4, 4]$ makes the bridge actually richer or poorer. The resource capacity multiplies the carrying capacity of every producer on the bridge (Section~\ref{si:pars}). Since the resource capacity already acts in the warm-up phase, consumers that follow the hunger cue perceive its effect at $t_c$. Without random dispersal or adaptation, the rescued fraction of the hunger scenario peaks at $k_2 = 1$ for cold bridges and decreases for both poorer and richer bridges. We interpret this peak as follows: consumers do not enter a poorer bridge and do not leave a richer one (Fig.~\ref{fig:S_k2}a). For warm bridges other than the warmest ones, consumers cross only a rich bridge. The bridge is a home for the predators, $r^{\rm bridge}_{\rm pred} \geq 1$, only where it is rich and has a moderate temperature. On a poor bridge, as on a hot one, the predators hold little biomass (Fig.~\ref{fig:S_k2}c).

\FloatBarrier
\section{The lure and random dispersal combined}\label{si:further}\label{si:price}

For each combination of a share of random dispersal and a lure, $(\xi,\alpha_2)$, the rescued fraction $R$ and the $B_{\rm src}$ ratio $S$ are close to $\max\{R(\xi,0),\,R(0,\alpha_2)\}$ and $\min\{S(\xi,0),\,S(0,\alpha_2)\}$ (Fig.~\ref{fig:Figure_5}a,b). We compute the absolute deviations from these two forms within each seed, for the combinations in which each mechanism alone changes the response (by more than one consumer for $R$, by more than $0.01$ for $S$). Their medians over all such pairs of a combination and a seed are $0.00$ and $0.002$, compared with $0.28$ and $0.05$ for the additive forms $R(\xi,0) + R(0,\alpha_2) - R(0,0)$ and $S(\xi,0) + S(0,\alpha_2) - 1$.

Per rescued consumer, the median price of the lure at $\alpha_2 = 0.5625$ is 71 times that of random dispersal at the same rescued fraction, $\xi = 10^{-3}$ (95\,\% bootstrap interval 33 to 168). In each seed, the price of a mechanism is the consumer biomass that it costs the origin, divided by the number of consumers that it adds to those established at the destination. This biomass loss is $B_{\rm src}$ of the reference cell ($\xi = 0$, $\alpha_2 = 0$) minus that of the cell with the lure or random dispersal. Seeds in which the origin gains biomass enter the calculation with a negative price. Seeds in which the gain in consumers is not positive are left out: 17 of the 100 seeds of Fig.~\ref{fig:Figure_5}c for random dispersal and 12 for the lure. The ratio is the median price of the lure divided by that of random dispersal, each median taken over its own seeds. The interval is computed from 4000 resamples of the seeds with replacement, the same for both mechanisms. The hundredfold difference of the main text is the ratio of the median costs in the same 100 seeds, $30\,\%$ over $0.3\,\%$ of the consumer biomass of the origin (ratio 106; Fig.~\ref{fig:Figure_5}c), at median rescued fractions of $0.47$ for the lure and $0.46$ for random dispersal. The factor of 71 differs from it because the price is computed within each seed before the median is taken, and only over the seeds with a gain. The bootstrap interval of the factor of 71 contains the ratio of the median costs.

\begin{figure}[!htb]
    \centering
    \includegraphics[width=0.7\textwidth]{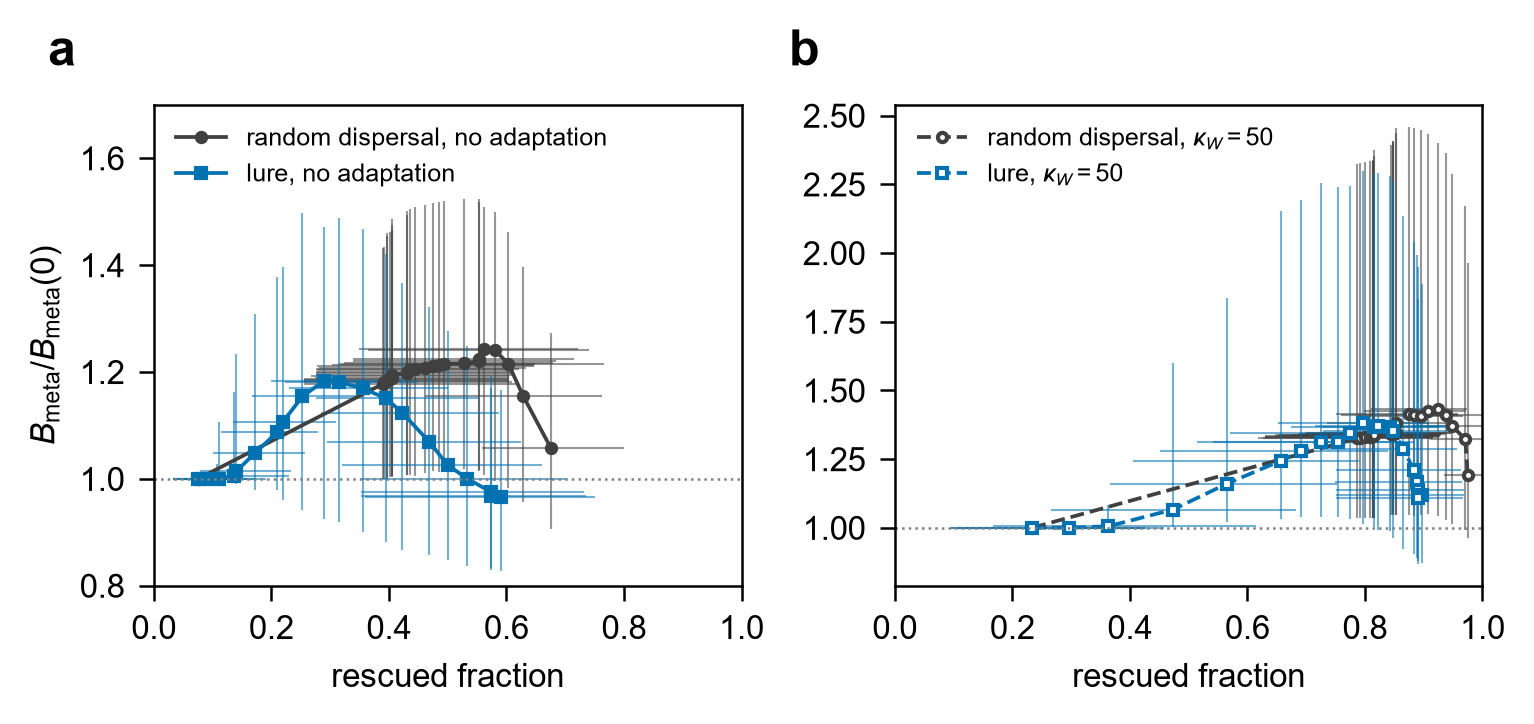}
    \caption{\textbf{Without thermal adaptation, at matched rescue, random dispersal raises the total consumer biomass more than the lure.} $B_{\rm meta}$ ratio (Table~\ref{tab:terms}) against the rescued fraction. Hunger scenario, $\Tmid = \SI{24}{\celsius}$, $D_0 = 10^{-7}$, 100 seeds. \textbf{a.} Without adaptation. \textbf{b.} With fast adaptation ($\kappa_W = 50$). Circles: $\xi$ from 0 to $10^{-1/4}$. Squares: $\alpha_2$ from 0 to 0.75. Medians, with the interquartile ranges of both coordinates as thin error bars at each marker. Dotted line: the reference.} \label{fig:S_Bmeta}
\end{figure}

At matched rescue, i.e., at about the same rescued fraction, the $B_{\rm meta}$ ratio is 1.21 with random dispersal at a rescued fraction of 0.46, compared with 1.07 with the lure at 0.47, with interquartile ranges of about 0.85 to 1.5 (Fig.~\ref{fig:S_Bmeta}a). At the strongest lure, $\alpha_2 = 0.75$, $B_{\rm meta}$ falls below its reference (0.965) because biomass entering the bridge under the lure dies there.

\end{document}